\documentclass[lettersize,journal]{IEEEtran}
\usepackage{amsmath,amsfonts}
\usepackage{algorithmic}
\usepackage{array}
\usepackage{booktabs}
\usepackage{subfig}
\usepackage{url}
\usepackage{verbatim}
\usepackage{graphicx}
\usepackage{cite}
\usepackage{float}
\usepackage{xcolor}
\usepackage{soul}
\usepackage{caption}
\usepackage{enumitem}
\usepackage{setspace}
\usepackage{makecell}
\usepackage{multirow}
\usepackage{mathtools}
\usepackage{algorithm}

\newcommand{\INPUT}{\item[\textbf{Input:}]}
\newcommand{\OUTPUT}{\item[\textbf{Output:}]}
\sethlcolor{yellow}
\begin{document}
	
	\title{An Extended Monostatic-to-Bistatic RCS Model with Experimental Validation for 6G ISAC Channel Modeling}
			
	\author{Yuanpeng Pei, Yuxiang Zhang, Jianhua Zhang, Shilin Luo, Yameng Liu and Tao Jiang
		\thanks{This work was supported in part by National Natural Science Foundation of China (62341128, 62321001, 62525101), National Key R\&D Program of China (2023YFB2904803), Guangdong Major Project of Basic and Applied Basic Research (2023B0303000001), Natural Science Foundation of Beijing Xiaomi Innovation Joint Foundation (L243002), Beijing University of Posts and Telecommunications-China Mobile Research Institute Joint Institute, and the Fundamental Research Funds for the Central Universities.}
		\thanks{Yuanpeng Pei, Yuxiang Zhang, Jianhua Zhang, and Shilin Luo are with the State Key Lab of Networking and Switching Technology, Beijing University of Posts and Telecommunications, Beijing 100876, China (email: Peiyp@bupt.edu.cn; zhangyx@bupt.edu.cn; jhzhang@bupt.edu.cn; luoshilin@bupt.edu.cn).
		
		Yameng Liu is with the State Key Laboratory of Space Network and Communications, Tsinghua University, Beijing 100084, China (email: liuyameng@tsinghua.edu.cn).
	
		Tao Jiang is with the Future Research Laboratory, China Mobile Research Institute, Beijing 100053, China (e-mail: jiangtao@chinamobile.com).}}
		
	\markboth{Journal of \LaTeX\ Class Files,~Vol.~14, No.~8, August~2021}%
	{Shell \MakeLowercase{\textit{et al.}}: A Sample Article Using IEEEtran.cls for IEEE Journals}
	
	\IEEEpubid{0000--0000/00\$00.00~\copyright~2021 IEEE}
	
	\maketitle
	
	\begin{abstract}
		Integrated sensing and communications (ISAC) systems rely on accurate radar cross section (RCS) modeling to predict target echo power and support realistic channel simulation. Most existing RCS modeling studies focus on monostatic configurations, whereas bistatic sensing with spatially separated transmitters and receivers requires additional consideration of the Tx--target--Rx geometry and target-dependent scattering behavior. In this paper, bistatic RCS measurements are conducted at 24~GHz for four representative ISAC targets, including a vehicle, an unmanned aerial vehicle (UAV), an automated guided vehicle (AGV), and a human body. The measurements show that directly using the monostatic-to-bistatic equivalence theorem (MBET), which approximates bistatic RCS with the monostatic RCS along the Tx--Rx angular bisector, leads to target-dependent deviations at large transmitter--receiver angular separations and residual local fluctuations over the observation angle. Therefore, a geometry-aware monostatic-to-bistatic RCS extension method is developed, where MBET is used as the baseline and further refined by an angular-dependent correction term and a positive residual fluctuation factor. Compared with the direct MBET-based extension, the correction term improves the agreement with the measured bistatic RCS by compensating for angular deviations. The residual fluctuation factor further captures the remaining local stochastic variations, with the Lognormal distribution selected as a stable unified fluctuation model. The proposed method therefore provides a practical low-complexity approach for deterministic--stochastic bistatic RCS generation in ISAC channel evaluation.
		
	\end{abstract}

	
	\section{Introduction}
	\bstctlcite{shortOpeningAuthors}
	\nocite{zhang2026channelmodeling,gong2025new,wang2025digitaltwin}
	\bstctlcite{restoreFullAuthors}
	Integrated Sensing and Communications (ISAC) is widely regarded as a key capability of future 6G networks \cite{zhang2026channelmodeling,gong2025new,wang2025digitaltwin,zhang2024integrated,gonzalezprelcic2024isac,zhang2024channel,liu2022survey,yu2025channelgpt}. In ISAC systems, the Radar Cross Section (RCS) serves as a fundamental parameter that quantifies the electromagnetic echo strength of a sensing target under a given illumination geometry \cite{balanis2012advanced}. Unlike conventional communication channel modeling, which primarily characterizes signal propagation between transceivers, ISAC channel modeling must additionally account for the target's RCS, as it directly determines the echo power in sensing links and thus fundamentally affects target detection and parameter estimation performance \cite{zhang2025unified,zhang2025research,liu2024shared,liu2025coupling,wei2025survey,zhang2024integrated,heggo2025isac}, making accurate RCS modeling essential for realistic ISAC system evaluation \cite{zhang2024latest,zhao2025buptcmcc,li2026digitaltwin}.
	
	RCS characterization has been widely studied in radar and sensing systems. Classical statistical models, such as the Swerling models, describe target echo fluctuations through probability distributions and have been widely used in conventional radar systems \cite{swerling1960probability}. For ISAC applications, statistical and deterministic RCS characterization has also been investigated in indoor factory scenarios at millimeter-wave bands \cite{azim2025statistical}. In particular, the unified RCS modeling studies in \cite{zhang2025unified,zhang2025research} provide experimentally validated modeling methods for typical ISAC targets, including UAVs, vehicles, and humans, and serve as an important basis for ISAC channel standardization. These studies provide valuable foundations for target scattering modeling. However, the existing ISAC-oriented RCS modeling works mainly focus on monostatic sensing configurations, whereas practical ISAC deployments may involve spatially separated sensing transmitters and receivers, where bistatic RCS becomes necessary \cite{jiao2025bistatic,luo2024bistatic}.
	
	Compared with monostatic RCS, bistatic RCS depends jointly on the incident and scattering directions, while practical RCS signatures are also affected by target aspect, frequency, polarization, and target properties~\cite{deep2020pedestrian,ezuma2022rcs,lu2023transparent}. As a result, direct bistatic RCS characterization over a wide angular region is generally more complex than monostatic characterization. Although preliminary bistatic RCS measurements have been reported for UAVs and indoor targets~\cite{das2025drone,azim2025statistical}, existing studies are mostly limited to specific target types, measurement scenarios, or isolated statistical analysis. Therefore, a systematic and low-complexity bistatic RCS modeling approach is still needed for ISAC channel evaluation.
	
	\IEEEpubidadjcol
	The Monostatic-to-Bistatic Equivalence Theorem (MBET) provides an attractive engineering approximation for deriving bistatic RCS from monostatic measurements \cite{kell1965derivation,willis2005bistatic}. In MBET, the bistatic RCS is approximated by the monostatic RCS observed from the angular bisector direction with an equivalent frequency scaling. This approximation is effective when the transmitter--receiver angular separation is relatively small, since the transmitter and receiver observe the target from similar directions \cite{kell1965derivation,willis2005bistatic}. However, as the separation increases, the two sides may interact with different effective scattering centers, leading to target-dependent deviations from the MBET-based baseline prediction \cite{kim2010effects,zhang2025unified}. Recent studies have explored modified MBET variants for reconfigurable intelligent surfaces and other structures \cite{bette2025extension,bette2025monostatic,noh2022communication}. Nevertheless, experimental studies on complex ISAC targets, such as UAVs, indicate that the accuracy of MBET may vary non-monotonically with the transmitter--receiver angular separation and frequency \cite{das2025mbet}. These findings suggest that MBET is suitable as a physically interpretable baseline, but it needs to be further adapted to make use of existing monostatic RCS modeling results while accounting for complex ISAC targets and wide-angle Tx--Rx sensing geometries.
	
	To address this problem, this paper proposes a geometry-aware monostatic-to-bistatic RCS extension model for ISAC channel modeling. The proposed model aims to improve the applicability of monostatic RCS models to practical bistatic sensing geometries while maintaining low modeling complexity. The main contributions are summarized as follows:
	
	\begin{itemize}
		\item A 24-GHz bistatic RCS measurement campaign is conducted for four representative ISAC targets, including a vehicle, a UAV, an AGV, and a human. The measurements cover different Tx--Rx sensing geometries and provide the experimental basis for bistatic RCS modeling and monostatic-to-bistatic extension evaluation.
		
		\item A geometry-aware monostatic-to-bistatic RCS extension method is developed by refining the classical MBET baseline. Specifically, MBET provides an initial bistatic RCS prediction from the monostatic RCS model, an angular-dependent correction term compensates for the systematic geometry-induced deviation, and a positive residual fluctuation factor describes the remaining local variations in the linear domain.
		
		\item The proposed method is parameterized and evaluated using the measured data. The angular correction functions are compared with the direct MBET-based extension using a weighted metric combining correlation coefficient and root-mean-square error (RMSE), while the residual fluctuation distributions are evaluated using the Jensen--Shannon divergence. The results show that the correction term improves the agreement with the measured bistatic RCS, and the lognormal distribution can serve as a stable unified fluctuation model for bistatic RCS generation.
		
	\end{itemize}
	
	The remainder of this paper is organized as follows. Section~2 describes the bistatic RCS measurement campaign and the main measurement observations. Section~3 presents the proposed monostatic-to-bistatic RCS extension model. Section~4 provides the measurement-driven parameterization and evaluation results. Finally, Section~5 concludes the paper.
	
	\section{Channel Measurements and Results}
	
	\subsection{Channel Measurement Setup and Configuration}
	
\begin{figure}[!h]
		\centering
		\includegraphics[width=0.50\textwidth]{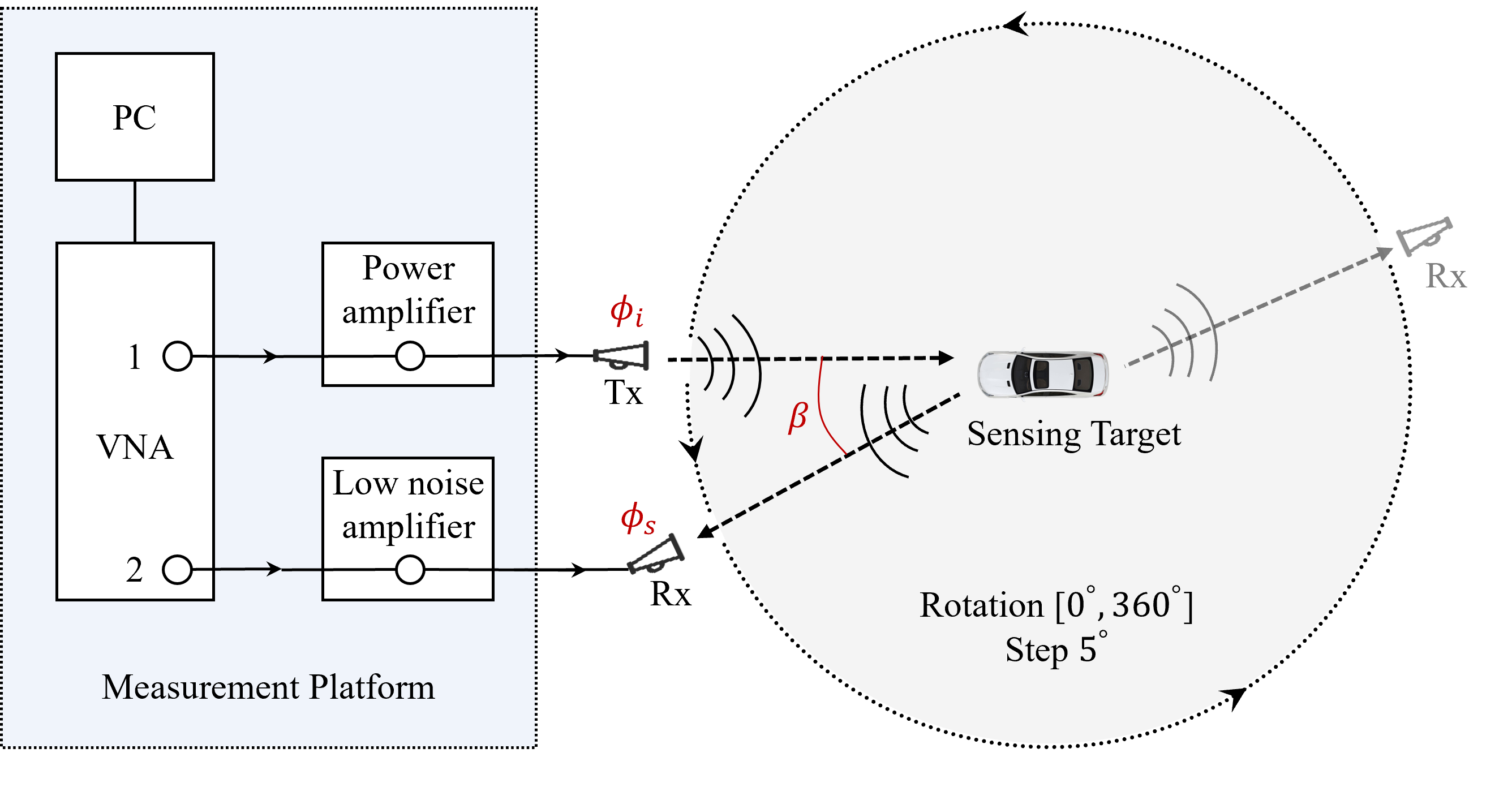}
		\caption{VNA-based measurement platform and horizontal-plane Tx--target--Rx geometry.}
		\label{fig:platform}
	\end{figure}

	As shown in Fig.~\ref{fig:platform}, the channel measurement system was built around a vector network analyzer (VNA), together with a power amplifier, a low-noise amplifier, two horn antennas, a PC controller, and auxiliary RF components. The VNA generated the stepped-frequency excitation signal and recorded the complex frequency-domain channel response. The power amplifier was used to enhance the transmitted signal, while the low-noise amplifier improved the received signal level before acquisition. The two horn antennas were used as the transmitter (Tx) and receiver (Rx), respectively. The detailed measurement configuration is summarized in Table~\ref{tab:configuration}.
	
	\begin{table}[!h]
		\caption{Measurement Configuration}
		\label{tab:configuration}
		\centering
		\footnotesize
		\renewcommand{\arraystretch}{1.2}
		\setlength{\tabcolsep}{5pt}
		\begin{tabular}{m{0.45\linewidth} m{0.45\linewidth}}
			\toprule
			\textbf{Item} & \textbf{Value} \\
			\midrule
			Target types & Vehicle, UAV, AGV, Human \\
			Measurement scenario & Open field \\
			Antenna type & Horn antenna \\
			Center frequency & 24~GHz \\
			Number of frequency samples & 801 \\
			Bandwidth & 3~GHz \\
			Polarization & Vertical \\
			Distance to sensing target & vehicle (6~m); UAV, AGV, human subject (3~m) \\
			Rx azimuth range & \(0^\circ\)--\(360^\circ\) \\
			Rx angular step & \(5^\circ\) \\
			Antenna height & Aligned with the center height of the sensing target \\
			\bottomrule
		\end{tabular}
	\end{table}
	
	\begin{figure}[!h]
		\centering
		\subfloat[]
		{
			\includegraphics[width=0.23\textwidth]{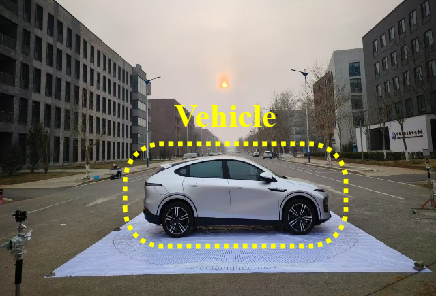}
		}
		\subfloat[]
		{
			\includegraphics[width=0.23\textwidth]{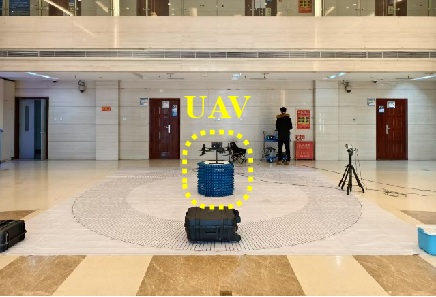}
		}
		\\
		\subfloat[]
		{
			\includegraphics[width=0.23\textwidth]{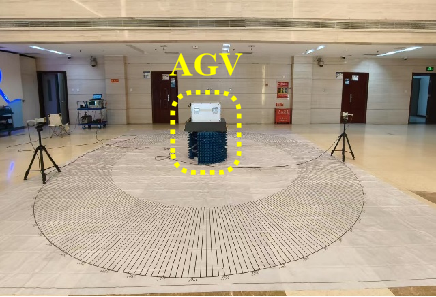}
		}
		\subfloat[]
		{
			\includegraphics[width=0.23\textwidth]{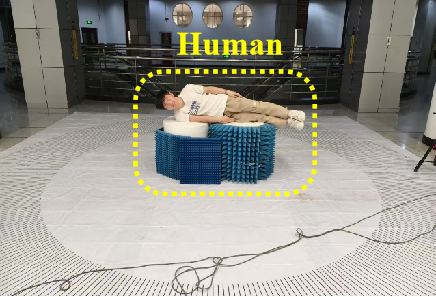}
		}
		\caption{Photographs of the four measured sensing targets: (a) vehicle, (b) UAV, (c) AGV, and (d) human subject.}
		\label{fig:scenario}
	\end{figure}
	
	The measurements were conducted under low-clutter conditions to suppress background clutter and unwanted multipath reflections, so that the dominant echo component within the target-delay window could be mainly attributed to the Tx--target--Rx scattering path. Fig.~\ref{fig:scenario} shows photographs of the four measured sensing targets. The two horn antennas were positioned on a measurement circle around the target, and the sensing target was mounted on an automated turntable at the center of the measurement area, so that its aspect angle could be accurately controlled. 
	During the bistatic measurements, the sensing target remained fixed at the center of the measurement area. For each selected Tx position, corresponding to a given incident azimuth \(\phi_i\), the Rx was rotated around the target in \(5^\circ\) increments to collect bistatic RCS data. 
	The Rx azimuth is denoted by \(\phi_s\), and the transmitter--receiver angular separation is defined as:
	\begin{equation}
		\beta=\min\left(|\phi_s-\phi_i|,2\pi-|\phi_s-\phi_i|\right),
	\end{equation}
	where \(\beta\) is the smaller angular separation between the Tx and Rx directions, with \(0\leq \beta \leq \pi\), corresponding to \(0^\circ\)--\(180^\circ\). To enable direct comparison between monostatic and bistatic RCS characteristics, monostatic-reference measurements were also performed using the same frequency band, polarization, and antenna configuration. In these measurements, the Tx and Rx were placed close to each other to approximate the monostatic observation geometry. All measurements were conducted in the horizontal plane, corresponding to \(\theta=90^\circ\) under the adopted spherical-coordinate definition. 
	
	It should be noted that this measurement campaign focuses on effective RCS characteristics under practical finite-distance ISAC sensing conditions, rather than on conventional far-field RCS calibration\cite{Melin1987RCS,Tegowski2025NearField,Tegowski2026RadarChannel}. This configuration is relevant to ISAC channel modeling because practical ISAC sensing is usually performed at finite target distances, while the consistent measurement setup enables meaningful comparison between monostatic-reference and bistatic RCS characteristics.
	
	Four representative sensing targets were selected in this measurement campaign, namely a vehicle, a UAV, an AGV, and a human body. These targets correspond to typical ISAC application scenarios and exhibit distinct scattering characteristics due to their differences in size, geometry, material composition, and structural complexity. Therefore, they provide a suitable basis for comparing bistatic RCS behaviors across different target categories:
	
	\begin{itemize}
		\item \textbf{The vehicle} represents a large metallic target with strong reflections from its body surfaces and structural edges. An Xpeng G6 with dimensions of \(4.75~\mathrm{m} \times 1.92~\mathrm{m} \times 1.65~\mathrm{m}\) was measured.
		
		\item \textbf{The UAV} represents a small but structurally complex target, where the arms, rotors, landing gear, and central body may contribute differently to the overall scattering response. A DJI M350 with dimensions of \(0.81~\mathrm{m} \times 0.67~\mathrm{m} \times 0.43~\mathrm{m}\) was measured.
		
		\item \textbf{The AGV} represents a compact target with a relatively regular geometry, whose scattering is mainly influenced by surface reflections and edge diffraction. An AGV with dimensions of \(0.9~\mathrm{m} \times 0.6~\mathrm{m} \times 0.6~\mathrm{m}\) was measured.
		
		\item \textbf{The human} represents a low-RCS dielectric target with an irregular shape and relatively diffuse scattering characteristics. A human subject with a height of \(1.8~\mathrm{m}\) and a weight of \(70~\mathrm{kg}\) was measured.
	\end{itemize}
	
	\subsection{RCS Extraction Method}
	
	In the post-processing stage, the measured frequency-domain channel response is first converted into the time-domain response through the inverse fast Fourier transform (IFFT). The direct-connection measurement is used to remove the response of the measurement chain, including the cables, amplifiers, and VNA ports, and the Tx/Rx antenna gains are then compensated. After these operations, the remaining response mainly reflects the propagation attenuation and target-scattering effects. This gain-normalized time-domain response is denoted as \(h(\tau)\), and \(|h(\tau)|^2\) represents the normalized received echo power at delay \(\tau\).
	
	For the bistatic case, the expected target delay is given by:
	\begin{equation}
		\tau_0=\frac{R_t+R_r}{c},
	\end{equation}
	where \(R_t\) and \(R_r\) denote the Tx-to-target and target-to-Rx distances, respectively, and \(c\) is the speed of light. The normalized target echo power is calculated as:
	\begin{equation}
		\eta_{\mathrm{tar}}
		=
		\sum_{\tau \in \mathcal{T}(\tau_0)}
		|h(\tau)|^2 ,
	\end{equation}
	where \(\mathcal{T}(\tau_0)\) denotes the delay window around \(\tau_0\).
	
	\begin{figure}[!h]
		\centering
		\subfloat[]
		{
			\includegraphics[width=0.23\textwidth]{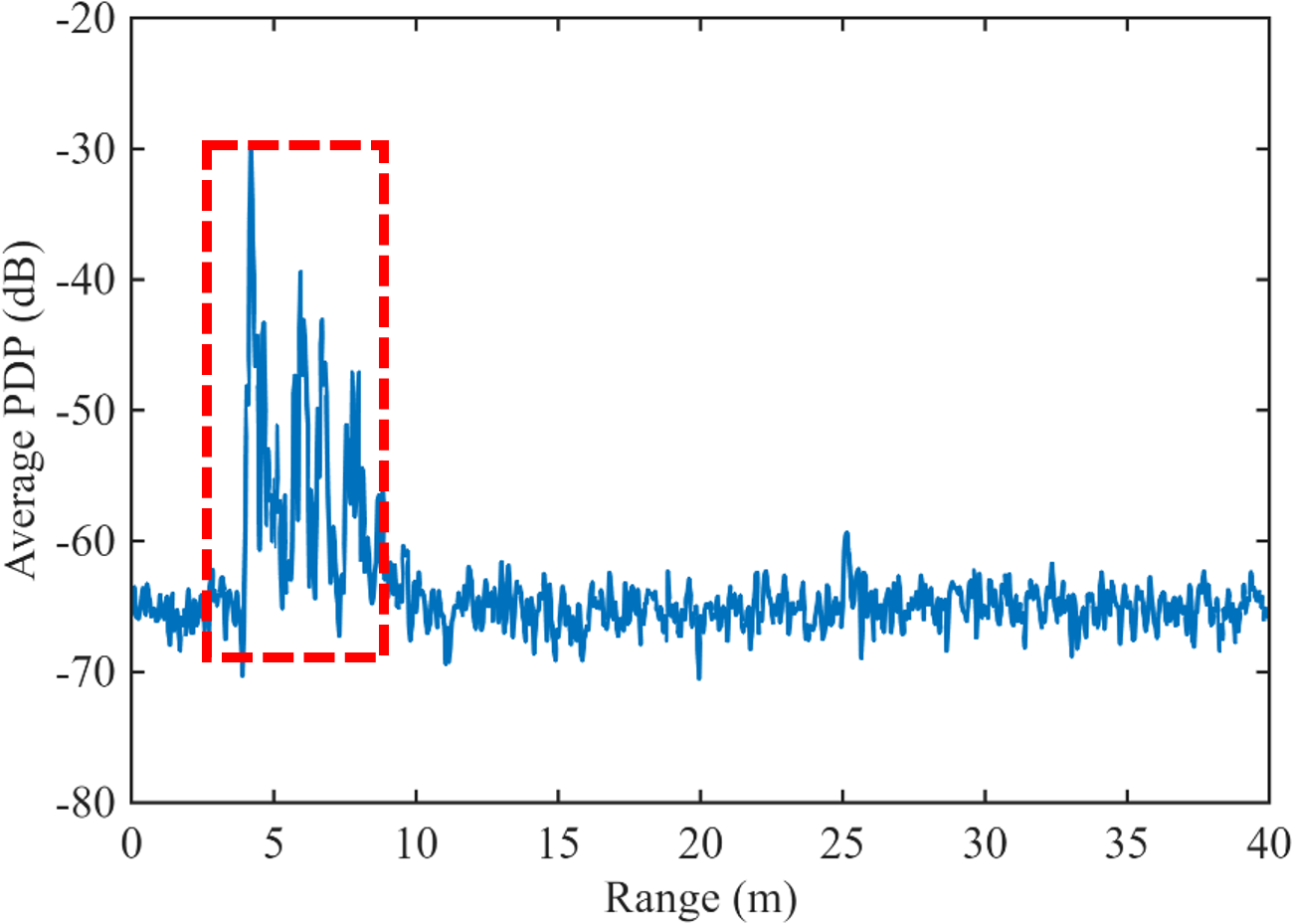}
		}
		\subfloat[]
		{
			\includegraphics[width=0.23\textwidth]{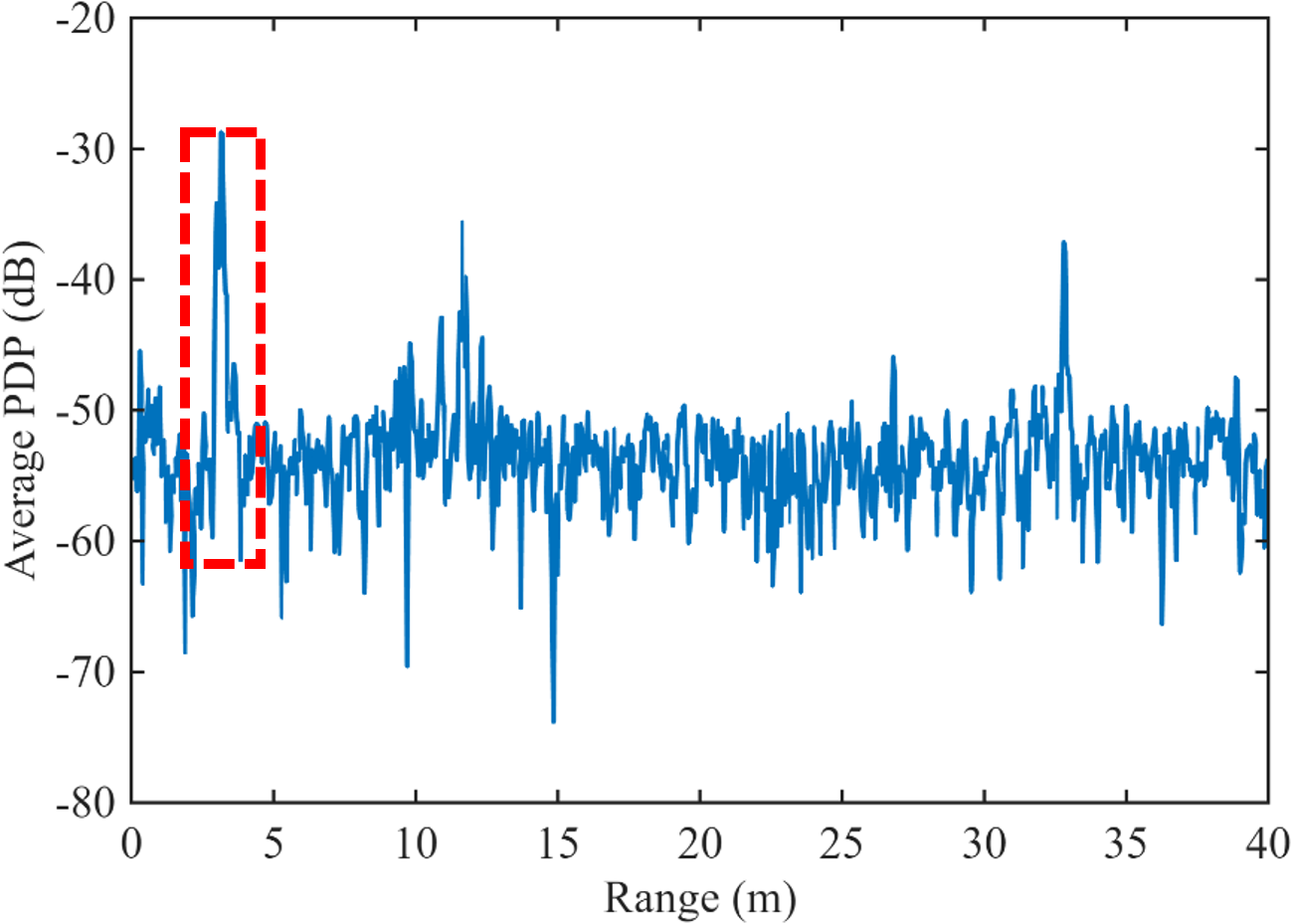}
		}
		\\
		\subfloat[]
		{
			\includegraphics[width=0.23\textwidth]{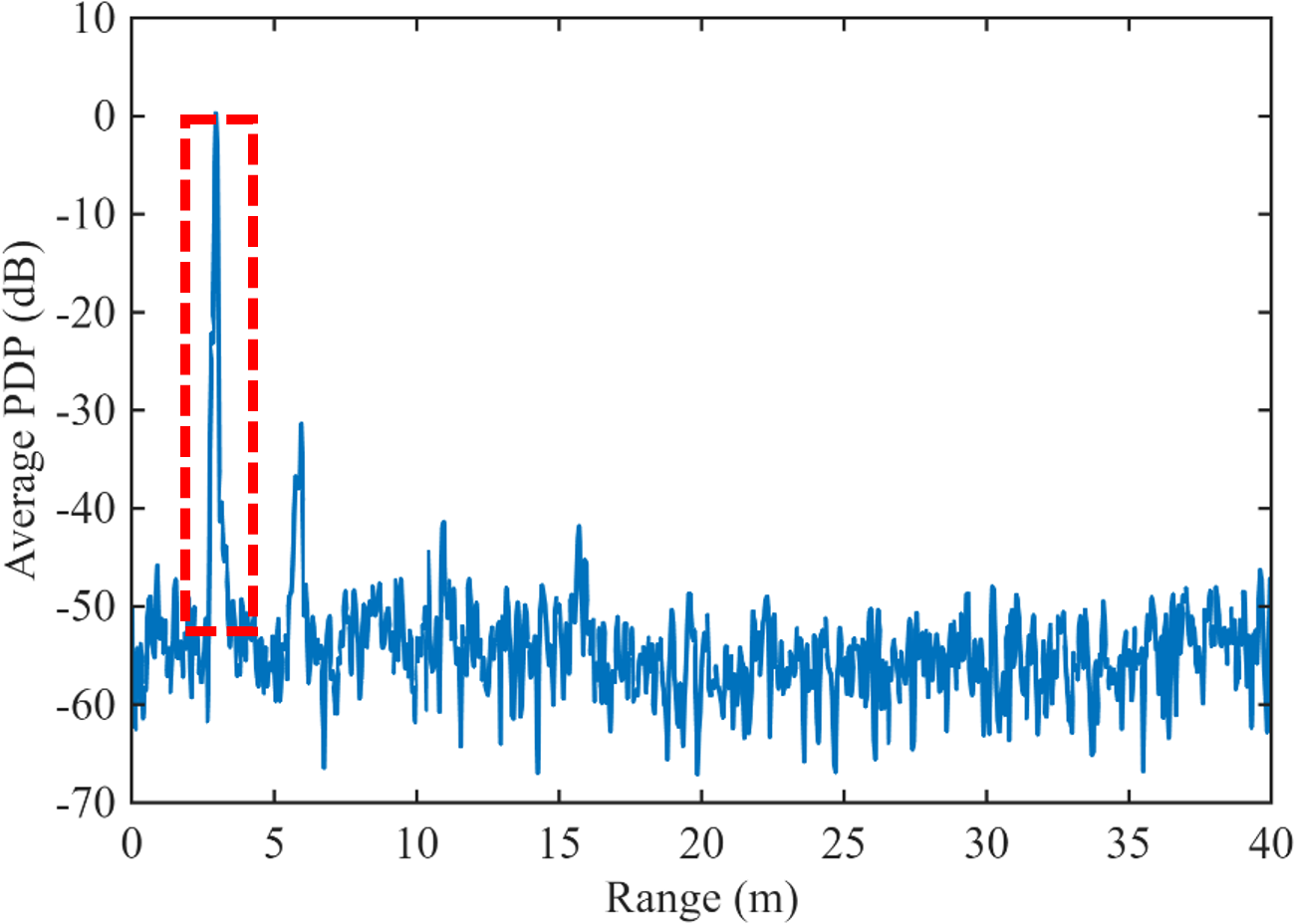}
		}
		\subfloat[]
		{
			\includegraphics[width=0.23\textwidth]{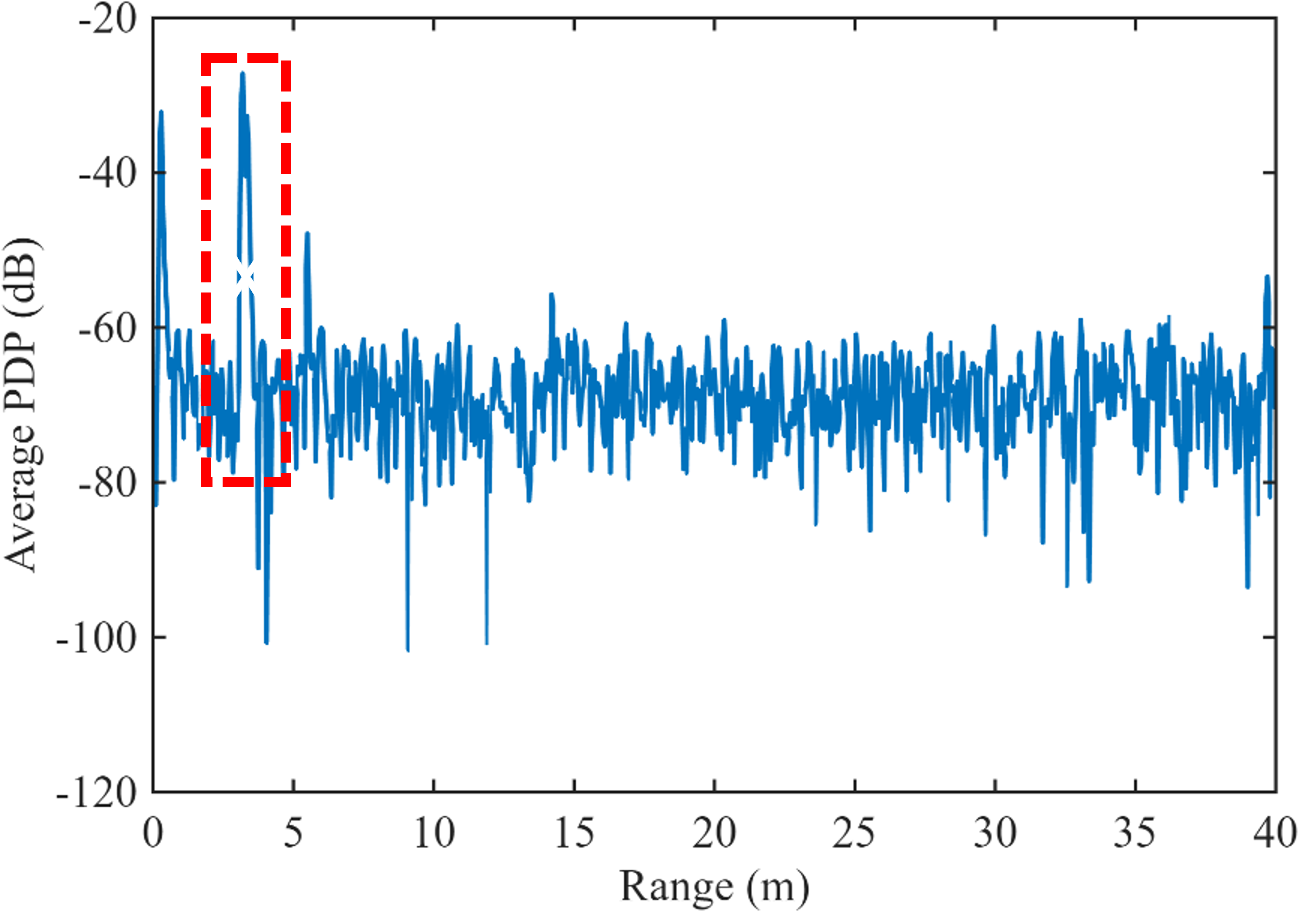}
		}
		\caption{Examples of PDP-based target echo extraction after calibration: (a) vehicle, (b) UAV, (c) AGV, and (d) human subject.}
		\label{fig:pdp}
	\end{figure}
	
	\begin{figure*}[!h]
		\centering
		\includegraphics[width=1.0\textwidth]{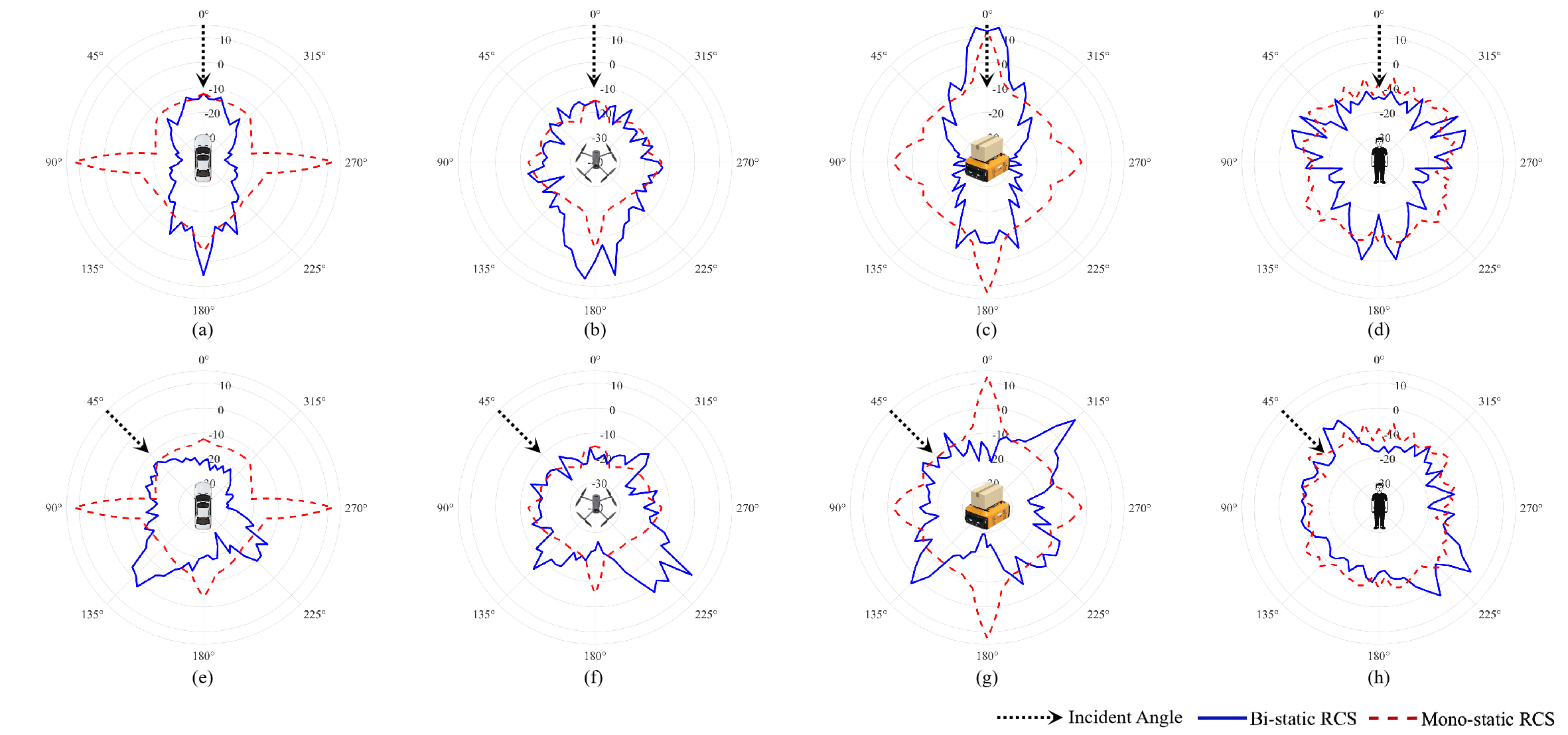}
		\caption{Measured bistatic RCS and monostatic-reference RCS patterns at incident azimuths of \(0^\circ\) and \(45^\circ\). (a), (e): vehicle; (b), (f): UAV; (c), (g): AGV; (d), (h): human subject.}
		\label{fig:result}
	\end{figure*}
	
	Fig.~\ref{fig:pdp} shows examples of the power delay profile (PDP)-based target echo extraction for the four measured targets. In each subplot, the blue curve represents the measured PDP, and the red dashed rectangle marks the target-delay window. The summed power within the red dashed rectangle is taken as the normalized target echo power \(\eta_{\mathrm{tar}}\). Although the PDP shapes vary across different targets, the target echo power is consistently obtained by summing the samples within the selected delay window.
	
	According to the bistatic radar equation, the received target echo power can be expressed as:
	\begin{equation}
		P_{\mathrm{r}}
		=
		P_{\mathrm{t}}G_{\mathrm{t}}G_{\mathrm{r}}
		\frac{\lambda^2\sigma_{\mathrm{bi}}}
		{(4\pi)^3R_{\mathrm{t}}^2R_{\mathrm{r}}^2},
	\end{equation}
	where \(P_{\mathrm{t}}\) is the transmitted power, \(G_{\mathrm{t}}\) and \(G_{\mathrm{r}}\) are the Tx and Rx antenna gains, respectively, \(\lambda\) is the wavelength, \(R_{\mathrm{t}}\) and \(R_{\mathrm{r}}\) denote the Tx-to-target and target-to-Rx distances, and \(\sigma_{\mathrm{bi}}\) is the bistatic RCS in the linear domain. Since \(h(\tau)\) has been calibrated to remove the measurement-system response and compensate the Tx/Rx antenna gains, the extracted target echo power \(\eta_{\mathrm{tar}}\) corresponds to the normalized received power, i.e.,
	\begin{equation}
		\eta_{\mathrm{tar}}
		=
		\frac{P_{\mathrm{r}}}{P_{\mathrm{t}}G_{\mathrm{t}}G_{\mathrm{r}}}.
	\end{equation}
	Therefore, the gain-normalized bistatic radar equation becomes:
	\begin{equation}
		\eta_{\mathrm{tar}}
		=
		\frac{\lambda^2\sigma_{\mathrm{bi}}}
		{(4\pi)^3R_{\mathrm{t}}^2R_{\mathrm{r}}^2}.
	\end{equation}
	Accordingly, the bistatic RCS is obtained as:
	\begin{equation}
		\sigma_{\mathrm{bi}}
		=
		\frac{(4\pi)^3R_{\mathrm{t}}^2R_{\mathrm{r}}^2}
		{\lambda^2}
		\eta_{\mathrm{tar}} .
	\end{equation}
	
	\begin{figure*}[!t]
		\centering
		\subfloat[]
		{
			\raisebox{0.8cm}{
				\includegraphics[width=0.5\textwidth]{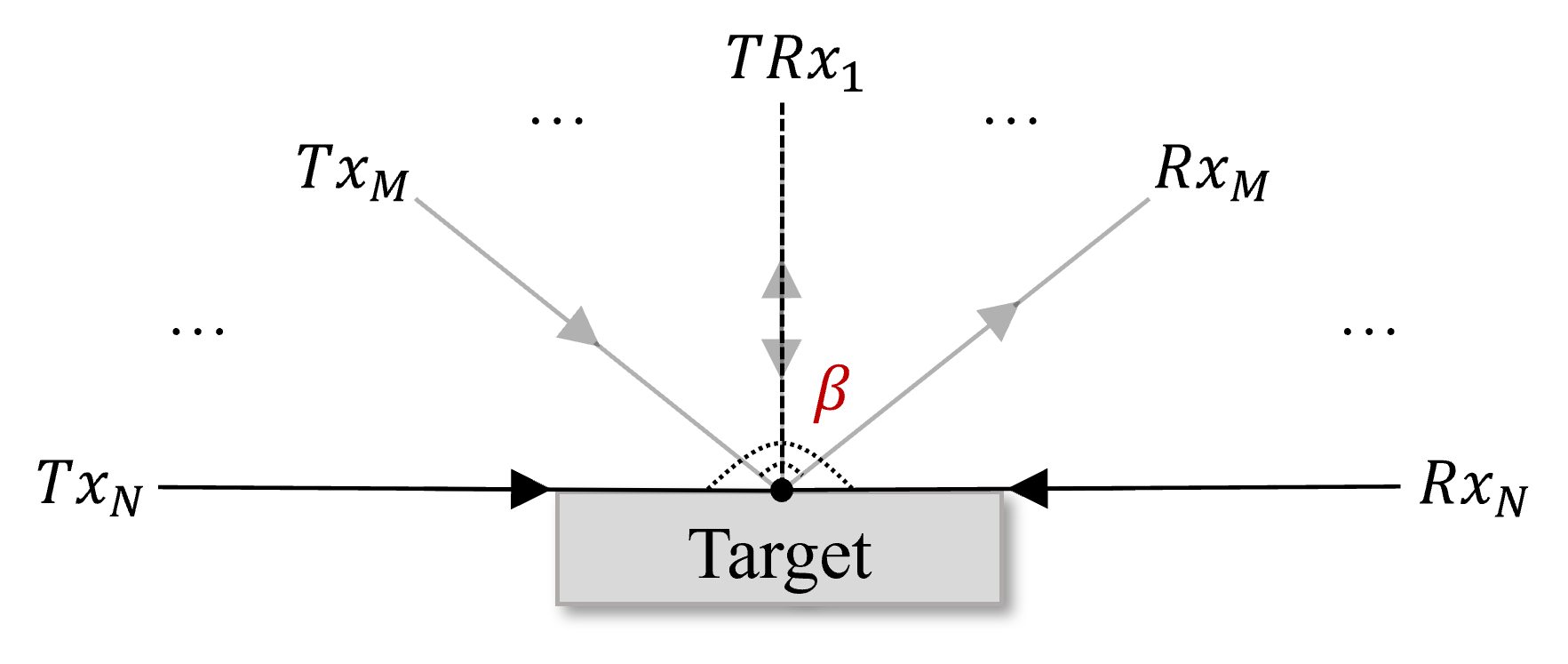}
			}
		}
		\hspace{0.03\textwidth}
		\subfloat[]
		{
			\includegraphics[width=0.40\textwidth]{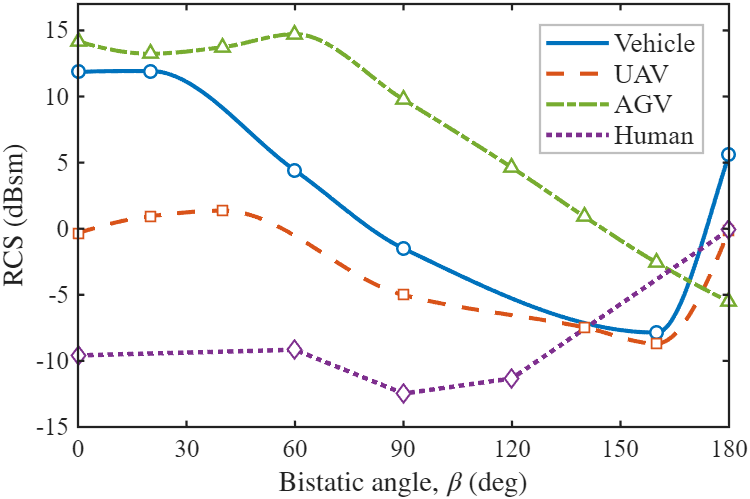}
		}
		\caption{RCS variation with the transmitter--receiver angular separation \(\beta\): (a) symmetric Tx--Rx observation geometry; (b) measured RCS versus \(\beta\).}
		\label{fig:result1}
	\end{figure*}
	
	\noindent Finally, the bistatic RCS is expressed in dBsm, i.e., dB relative to \(1~\mathrm{m}^2\), as:
	\begin{equation}
		\sigma_{\mathrm{bi,dB}}
		=
		10\log_{10}\left(\sigma_{\mathrm{bi}}\right).
	\end{equation}
	
	For the monostatic case, the same extraction procedure is used, while the expected target delay is determined by the round-trip propagation path, i.e., \(\tau_0=2R/c\).
	
	\subsection{Measurement Results and Analysis}
	
	To investigate the bistatic scattering characteristics of different sensing targets, Fig.~\ref{fig:result} presents the measured bistatic RCS patterns under incident azimuths of \(0^\circ\) and \(45^\circ\). The blue solid curves denote the measured bistatic RCS, the red dashed curves denote the corresponding monostatic RCS, and the black arrows indicate the incident directions. In addition, Fig.~\ref{fig:result1} shows the RCS variation with \(\beta\), where the symmetric Tx--Rx observation cases are extracted from the measured bistatic RCS data.
	
	The measured results first show that bistatic RCS is jointly determined by the incident direction and the receiver observation direction. For the same target, changing the incident direction leads to different angular RCS patterns. Under a fixed incident direction, the RCS also varies with the receiver angle. Therefore, bistatic RCS cannot be described only by the target type or by a single observation angle, but should be modeled according to the complete Tx--target--Rx geometry.
	
	The comparison between the bistatic and monostatic RCS further indicates that monostatic RCS can provide a useful reference for bistatic RCS modeling, but cannot be directly used as its replacement. In some angular regions, especially when the transmitter and receiver are close in angle, the bistatic and monostatic RCS curves show similar trends. This observation supports the use of a monostatic-based baseline model. However, clear differences appear when the transmitter and receiver are more widely separated, suggesting that an additional correction is required to account for the angular separation between the Tx and Rx.
	This effect is more clearly observed in Fig.~\ref{fig:result1}. As \(\beta\) increases, the RCS changes noticeably, and the variation trend depends on the target. The vehicle and UAV generally show a decreasing-then-slightly-increasing trend, the AGV shows an overall decreasing trend, while the human target tends to increase at large \(\beta\). 
	The different trends can be associated with the distinct scattering structures of the four targets. The vehicle and AGV contain relatively large metallic surfaces and pronounced structural edges, the UAV consists of multiple small and spatially distributed scattering components, and the human body exhibits a more irregular and diffuse scattering response. Consequently, their dominant scattering contributions evolve differently with the bistatic geometry.
	These target-dependent trends indicate that the transmitter--receiver angular separation should be explicitly included in bistatic RCS modeling, rather than being treated as a secondary effect.
	
	In addition to the systematic angular variation, local fluctuations can also be observed in the measured bistatic RCS curves. These fluctuations are mainly caused by the fact that different parts of the target may dominate the scattering at different observation angles. As a result, a purely deterministic model can capture the main angular trend, but it is not sufficient to fully describe the measured bistatic RCS. 
	
	These observations motivate the proposed modeling method: MBET is used as the monostatic-to-bistatic baseline, an angle-dependent correction term is introduced to compensate for the systematic deviation associated with \(\beta\), and a statistical fluctuation term is used to characterize the remaining local variations.
	
	\section{Modeling Method of Bistatic RCS}
	
	\subsection{MBET Baseline and Modeling Framework}
	
\begin{figure}[!h]
		\centering
		\subfloat
		{
			\includegraphics[width=0.42\textwidth]{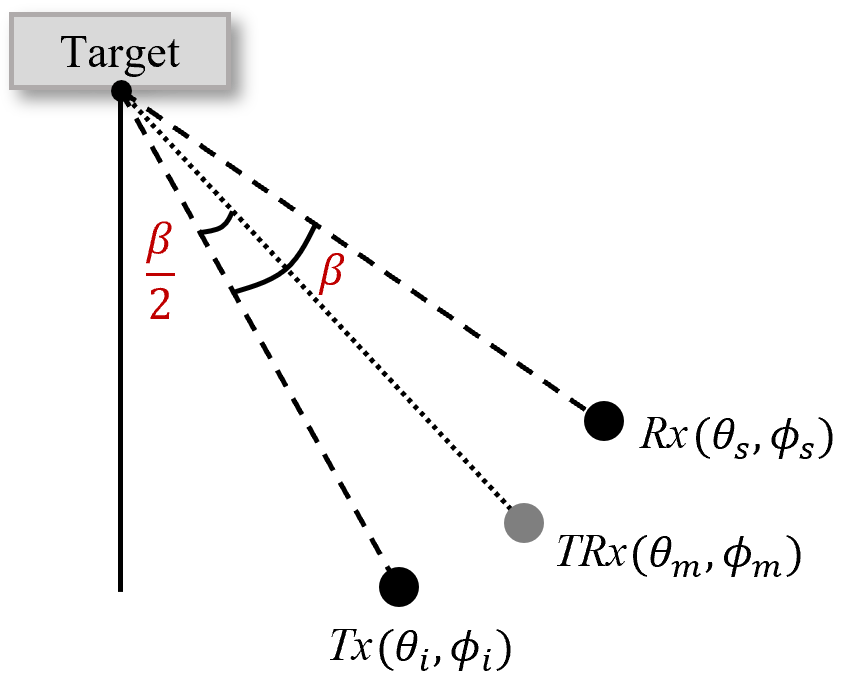}
		}
		\caption{Schematic of the geometric relationship for monostatic-to-bistatic equivalence.}
		\label{fig:bistatic_angle}
	\end{figure}

	The classical monostatic-to-bistatic equivalence theorem (MBET) provides a useful engineering approximation for relating monostatic and bistatic RCS in the small-\(\beta\) region \cite{kell1965derivation,schuh1994monostatic}. As illustrated in Fig.~\ref{fig:bistatic_angle}, MBET approximates the bistatic RCS by the monostatic RCS observed from the angular bisector direction, with a frequency scaling factor of \(\cos(\beta/2)\). In the dB domain, this relation can be expressed as:
	\begin{equation}
		\sigma_{\mathrm{bi\_dB}}^{\mathrm{MBET}}
		\left(f,\theta_{\mathrm{i}},\phi_{\mathrm{i}},\theta_{\mathrm{s}},\phi_{\mathrm{s}}\right)
		\approx
		\sigma_{\mathrm{mono}}
		\left(f\cos\frac{\beta}{2},\theta_{\mathrm{m}},\phi_{\mathrm{m}}\right),
	\end{equation}
	where \((\theta_{\mathrm{m}},\phi_{\mathrm{m}})\) denotes the bisector direction, and \((\theta_{\mathrm{i}},\phi_{\mathrm{i}})\), \((\theta_{\mathrm{s}},\phi_{\mathrm{s}})\) denote the incident and scattering directions, respectively. When \(\beta\) is small, \(\cos(\beta/2)\) approaches unity, and the bistatic RCS can be approximately represented by the monostatic RCS at the bisector direction.
	
	However, as \(\beta\) increases, the incident and scattering directions may interact with different effective scattering centers of the target, especially for targets with complex structures. Therefore, in this work, MBET is used as a physically interpretable baseline approximation rather than as a strict prediction model over the entire angular range. The large-\(\beta\) mismatch is further compensated by a measurement-driven correction term.
	
	\begin{figure*}[!t]
		\centering
		
		\begin{minipage}[t]{0.31\textwidth}
			\centering
			{\normalsize
				\[
				G_{\mathrm{sin}}(\beta)
				=
				-k_1\sin(k_2\beta/2)
				\]
			}
			\vspace{0.2em}
			\includegraphics[width=0.85\linewidth]{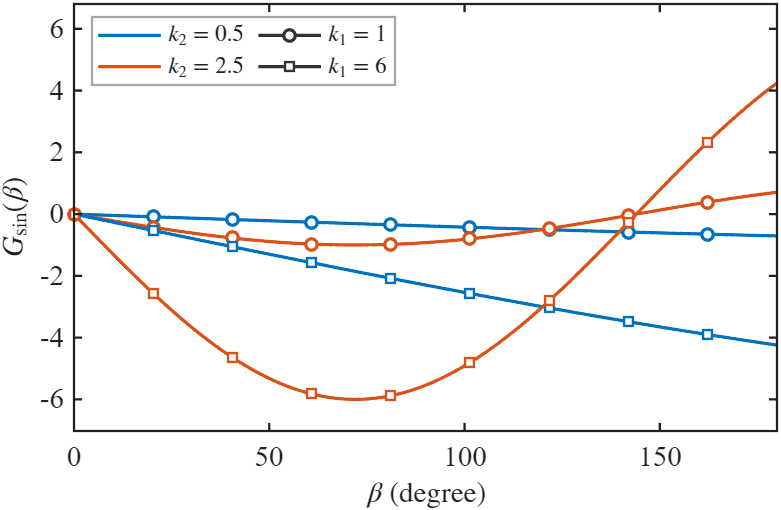}
			
			\vspace{0.2em}
			{\small (a) Sinusoidal}
		\end{minipage}
		\hfill
		\begin{minipage}[t]{0.31\textwidth}
			\centering
			{\normalsize
				\[
				G_{\mathrm{quad}}(\beta)
				=
				k_1(\beta/\pi)(\beta/\pi-k_2)
				\]
			}
			\vspace{0.2em}
			\includegraphics[width=0.85\linewidth]{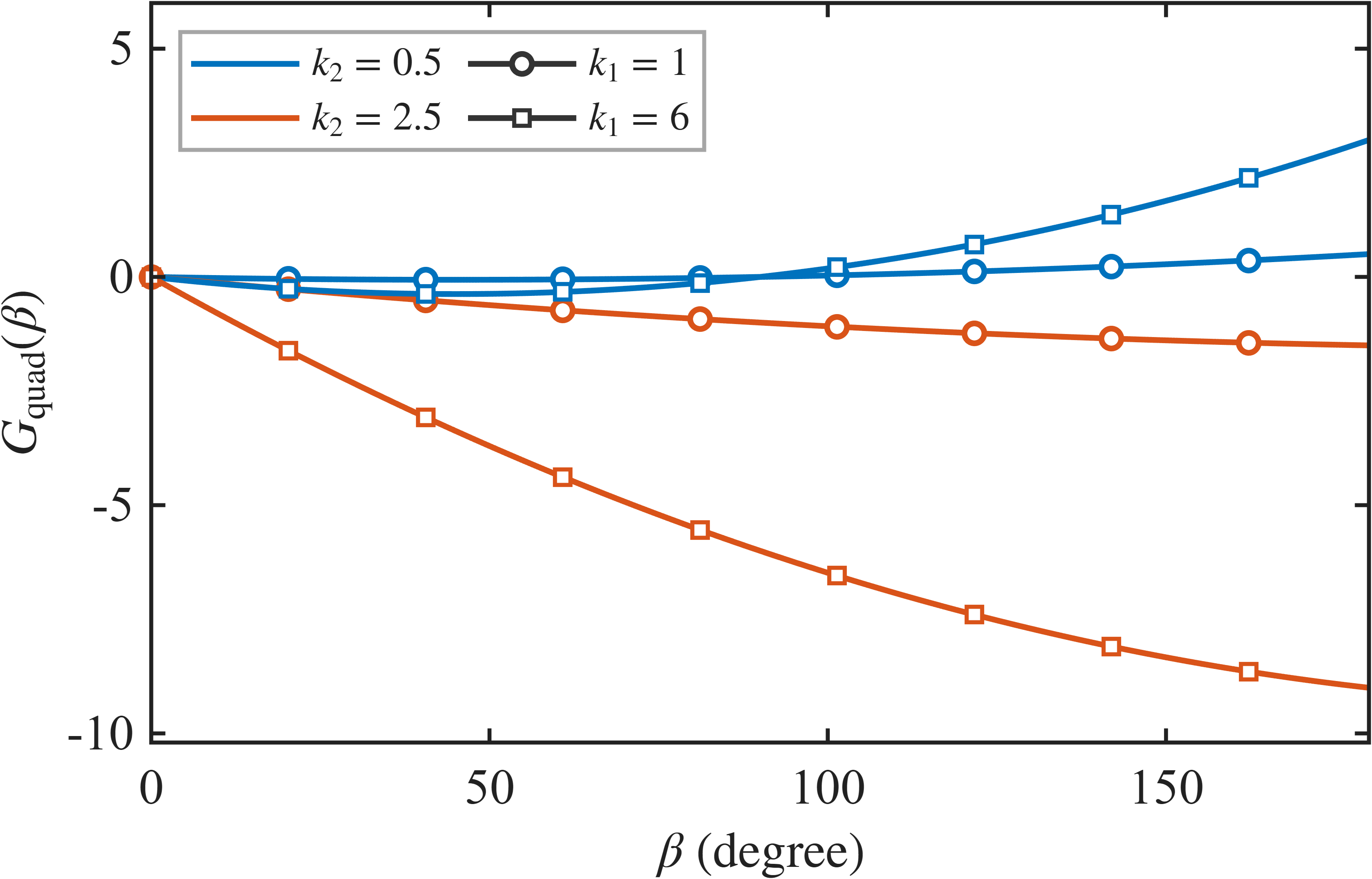}
			
			\vspace{0.2em}
			{\small (b) Quadratic}
		\end{minipage}
		\hfill
		\begin{minipage}[t]{0.31\textwidth}
			\centering
			{\normalsize
				\[
				G_{\mathrm{hyb}}(\beta)
				=
				k_1(\beta/\pi-\sin(k_2\beta))
				\]
			}
			\vspace{0.2em}
			\includegraphics[width=0.85\linewidth]{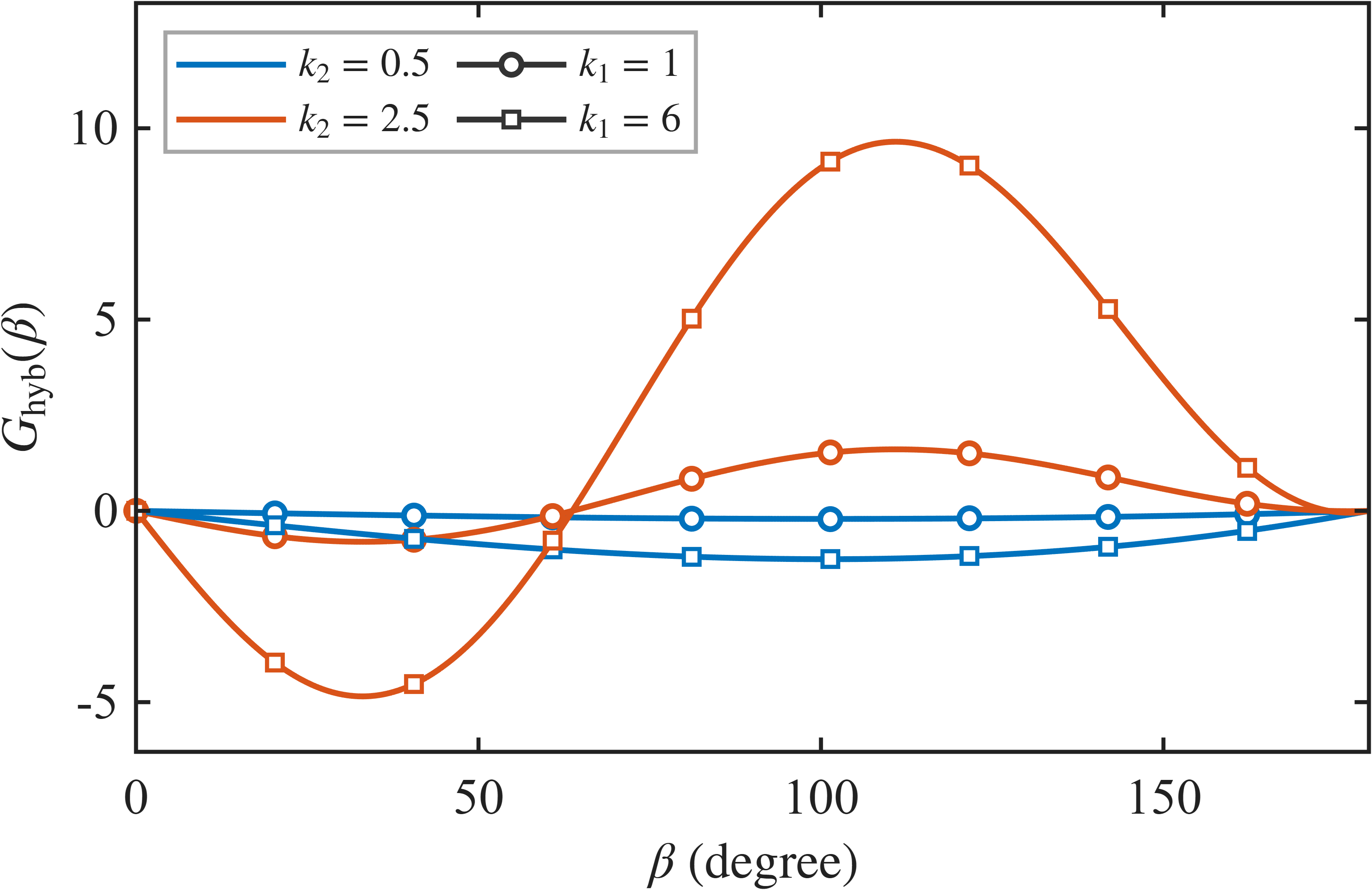}
			
			\vspace{0.2em}
			{\small (c) Hybrid}
		\end{minipage}
		
		\caption{Candidate \(\beta\)-dependent correction functions and representative curve shapes. The horizontal axis is shown in degrees for visualization, while \(\beta\) is evaluated in radians in the functions.}
		\label{fig:correction_functions}
	\end{figure*}
	
	Since the MBET-based baseline requires monostatic RCS information as input, the unified monostatic RCS modeling method in \cite{zhang2025unified} is adopted in this work. In that framework, the monostatic RCS in the dB domain is decomposed as:
	\begin{equation}
		\sigma_{\mathrm{mono,dB}}(f,\theta,\phi)
		=
		A(f)+B_1(\theta,\phi)+B_2,
	\end{equation}
	where \(A(f)\) represents the average frequency-dependent scattering level, \(B_1(\theta,\phi)\) describes the angular dependence, and \(B_2\) accounts for random fluctuations. In constructing the deterministic MBET baseline, only the frequency- and angle-dependent components $A(f)+B_1(\theta,\phi)$ are retained, while the monostatic random term $B_2$ is excluded to avoid double counting because the bistatic residual fluctuation is separately characterized by $B_{\mathrm{fluc}}$.
	
	Based on the monostatic RCS model, the proposed bistatic RCS model is formulated in the dB domain by adding an angle-dependent correction term and a residual fluctuation term to the MBET-based baseline:
	\begin{equation}
		\sigma_{\mathrm{bi,dB}}
		\left(f,\theta_{\mathrm{i}},\phi_{\mathrm{i}},\theta_{\mathrm{s}},\phi_{\mathrm{s}}\right)
		=
		\sigma_{\mathrm{bi,dB}}^{\mathrm{MBET}}
		+
		G(\beta)
		+
		B_{\mathrm{fluc}}.
	\end{equation}
	Here, \(\sigma_{\mathrm{bi,dB}}^{\mathrm{MBET}}\) gives the baseline prediction from the monostatic RCS model, \(G(\beta)\) captures the systematic \(\beta\)-dependent deviation observed in the measurements, and \(B_{\mathrm{fluc}}\) represents the remaining stochastic fluctuation. This formulation separates the bistatic RCS into complementary deterministic and stochastic components, where the MBET baseline and angular correction describe the systematic geometry-dependent variation, while the residual fluctuation term captures the remaining local variability that cannot be represented by a smooth deterministic function. The angular correction and fluctuation models are detailed in the following subsections.
	
	\subsection{Design of the Angular Correction Function}
	
	The angular correction function \(G(\beta)\) is introduced to describe the RCS variation associated with \(\beta\). Since the measured results show target-dependent angular trends, \(G(\beta)\) is designed as a low-complexity measurement-driven correction term rather than a fixed target-independent function. In this work, \(G(\beta)\) is added to the MBET-based baseline in the dB domain, and is therefore also expressed in dB. The design of \(G(\beta)\) follows three requirements:
	\begin{itemize}
		\item \textbf{Consistency at \(\beta=0\):} 
		When \(\beta=0\), the incident and scattering directions coincide, and the bistatic geometry reduces to the monostatic-equivalent case. In this case, no additional angular correction should be introduced. Therefore, the correction function should satisfy \(G(0)=0\), so that the proposed model remains consistent with the monostatic reference.
		
		\item \textbf{Low-complexity parameterization:} 
		The correction term is intended for ISAC channel modeling and system-level simulation, where simple and stable parameterization is preferred. Therefore, each candidate function is restricted to two tunable parameters.
		
		\item \textbf{Capability of describing typical angular trends:} 
		The measurements show that different targets exhibit different RCS variations with \(\beta\), such as monotonic decrease, decreasing-then-increasing behavior, and relatively flat-then-rising behavior. Therefore, the correction function should be flexible enough to represent these typical trends, while avoiding an overly complicated empirical fitting form.
	\end{itemize}
	
	Based on these considerations, the three two-parameter correction functions shown in Fig.~\ref{fig:correction_functions} are selected. They all satisfy the monostatic-consistency condition \(G(0)=0\), have the same number of tunable parameters, and can represent low-order variations with respect to \(\beta\). In these functions, \(k_1\) mainly determines the correction magnitude, while \(k_2\) controls the angular evolution. This makes the three candidates suitable for comparing different correction structures under the same modeling complexity.
	
	Fig.~\ref{fig:correction_functions} illustrates representative curve shapes of the three candidate functions. It can be seen that the three functions are all able to describe common angular correction trends, such as a gradual decrease or a decrease followed by recovery as \(\beta\) increases. However, they achieve these trends in different ways. The sinusoidal function changes smoothly within a bounded trigonometric segment, and is suitable for describing smooth attenuation or recovery over \(\beta\). The quadratic function uses a simple second-order curve, and therefore represents a more regular global bending trend. The hybrid function combines a linear term and a sinusoidal term, which makes the correction more asymmetric between small and large \(\beta\) values. In this way, the three candidates provide different but low-complexity descriptions of the systematic angular deviation from the MBET-based baseline prediction.
	
	\subsection{Statistical Modeling of Residual Fluctuations}
	
	After the deterministic angular correction is applied, the residual fluctuation is obtained from the remaining mismatch between the measured bistatic RCS and the deterministic model. Specifically, for each target, the residual samples are collected over all measured incident--scattering angle pairs. The dB-domain residual fluctuation samples are calculated as:
	\begin{equation}
		B_{\mathrm{res}}
		=
		\sigma_{\mathrm{bi\_dB}}^{\mathrm{meas}}
		-
		\left[
		\sigma_{\mathrm{bi\_dB}}^{\mathrm{MBET}}
		+
		G(\beta)
		\right],
	\end{equation}
	where \(\sigma_{\mathrm{bi\_dB}}^{\mathrm{meas}}\) denotes the measured bistatic RCS in dBsm. In this expression, all terms are evaluated over the measured incident--scattering angle pairs, and the subtraction is performed point by point. The resulting \(B_{\mathrm{res}}\) is treated as the residual fluctuation sample set for statistical modeling. These samples describe the RCS variations that remain after the MBET baseline and the deterministic angular correction, such as local scattering-center changes, surface roughness, structural details, and residual irregular scattering effects.
	
	Since RCS is a power-related quantity, the additive residual in the dB domain corresponds to a multiplicative fluctuation factor in the linear domain. Therefore, the residual fluctuation samples are first converted as:
	\begin{equation}
		X_{\mathrm{fluc}} = 10^{B_{\mathrm{res}}/10},
	\end{equation}
	where \(B_{\mathrm{res}}\) denotes the residual between the measured RCS and the deterministic prediction in the dB domain. The stochastic fluctuation is then modeled in the linear domain using candidate positive-valued distributions. To prevent the random fluctuation term from introducing an additional deterministic power offset, a unit-mean condition can be imposed on the linear-domain fluctuation factor, i.e.,
	\begin{equation}
		\mathbb{E}\left[\widetilde{X}_{\mathrm{fluc}}\right]=1.
	\end{equation}
	Under this condition, the fluctuation term only describes the random variation around the deterministic component, without changing its average power level. The candidate distributions used for fluctuation modeling are listed in Table~\ref{tab:fluctuation_distribution}.
	
	\begin{table}[!h]
		\caption{Candidate distributions for fluctuation modeling}
		\label{tab:fluctuation_distribution}
		\centering
		\footnotesize
		\renewcommand{\arraystretch}{1.5}
		\setlength{\tabcolsep}{5pt}
		\begin{tabular}{m{0.18\linewidth} m{0.55\linewidth} m{0.15\linewidth}}
			\toprule
			\textbf{Distribution} & \textbf{Probability density function} & \textbf{Parameters} \\
			\midrule
			
			Lognormal &
			\(\displaystyle
			f_{\mathrm{LN}}(x)=
			\frac{1}{x s\sqrt{2\pi}}
			\exp\!\left[-\frac{(\ln x-\mu)^2}{2s^2}\right]
			\) &
			\(\mu,s\) \\
			\addlinespace[4pt]
			
			Weibull &
			\(\displaystyle
			f_{\mathrm{W}}(x)=
			\frac{k}{\lambda}
			\left(\frac{x}{\lambda}\right)^{k-1}
			\exp\!\left[-\left(\frac{x}{\lambda}\right)^k\right]
			\) &
			\(\lambda,k\) \\
			\addlinespace[4pt]
			
			Gamma &
			\(\displaystyle
			f_{\Gamma}(x)=
			\frac{1}{\Gamma(\alpha)\theta^{\alpha}}
			x^{\alpha-1}
			\exp\!\left(-\frac{x}{\theta}\right)
			\) &
			\(\alpha,\theta\) \\
			
			\bottomrule
		\end{tabular}
	\end{table}
	
	For each candidate distribution, the unit-mean condition leads to a constraint between its two parameters. For the lognormal distribution, if
	\(\widetilde{X}_{\mathrm{fluc}}\sim\mathrm{Lognormal}(\mu,s)\), the unit-mean condition requires:
	\begin{equation}
		\mu=-\frac{s^2}{2}.
	\end{equation}
	For the Weibull distribution, if
	\(\widetilde{X}_{\mathrm{fluc}}\sim\mathrm{Weibull}(\lambda,k)\), the unit-mean condition requires:
	\begin{equation}
		\lambda
		=
		\frac{1}
		{\Gamma\left(1+\frac{1}{k}\right)}.
	\end{equation}
	For the gamma distribution, if
	\(\widetilde{X}_{\mathrm{fluc}}\sim\mathrm{Gamma}(\alpha,\theta)\), the unit-mean condition requires:
	\begin{equation}
		\theta=\frac{1}{\alpha}.
	\end{equation}
	
	\begin{algorithm}[!t]
		\caption{Measurement-driven modeling procedure for bistatic RCS}
		\label{alg:bistatic_rcs_modeling}
		\begin{algorithmic}[1]
			\INPUT Measured bistatic RCS \(\sigma_{\mathrm{bi,dB}}^{\mathrm{meas}}\), monostatic RCS model \(\sigma_{\mathrm{mono,dB}}\), candidate correction functions \(G(\beta;\mathbf{k})\), and candidate fluctuation distributions \(D(\boldsymbol{\theta})\)
			\OUTPUT Optimal correction function \(G^{\star}(\beta)\), correction parameter \(\mathbf{k}^{\star}\), fluctuation distribution \(D^{\star}\), and distribution parameter \(\boldsymbol{\theta}^{\star}\)
			
			\STATE Compute \(\beta\) and the angular bisector \(\phi_m\) for each angle pair \((\phi_i,\phi_s)\).
			\STATE Obtain the MBET-based baseline \(\sigma_{\mathrm{bi,dB}}^{\mathrm{MBET}}\) from \(\sigma_{\mathrm{mono,dB}}\).
			
			\FOR{each \(G(\beta;\mathbf{k})\)}
			\STATE Search \(\mathbf{k}\) and obtain the deterministic prediction \(\sigma_{\mathrm{det}}\).
			\STATE Evaluate the fitting score based on \(\rho\) and RMSE.
			\ENDFOR
			
			\STATE Select \(G^{\star}(\beta)\) and \(\mathbf{k}^{\star}\) with the best fitting score.
			\STATE Extract residual samples \(B_{\mathrm{res}}\) after deterministic correction.
			\STATE Convert \(B_{\mathrm{res}}\) to the linear-domain fluctuation factor \(X_{\mathrm{fluc}}\).
			
			\FOR{each \(D(\boldsymbol{\theta})\)}
			\STATE Fit \(D(\boldsymbol{\theta})\) to \(X_{\mathrm{fluc}}\) to obtain reference parameters.
			\STATE Impose the unit-mean constraint on \(\widetilde{X}_{\mathrm{fluc}}\).
			\STATE Search the remaining free parameter and evaluate the discrepancy from the empirical distribution.
			\ENDFOR
			
			\STATE Select \(D^{\star}\) and \(\boldsymbol{\theta}^{\star}\) with the minimum discrepancy.
			\STATE Obtain \(B_{\mathrm{fluc}}\) from \(\widetilde{X}_{\mathrm{fluc}}\sim D^{\star}(\boldsymbol{\theta}^{\star})\).
			\RETURN \(G^{\star}(\beta)\), \(\mathbf{k}^{\star}\), \(D^{\star}\), and \(\boldsymbol{\theta}^{\star}\).
		\end{algorithmic}
	\end{algorithm}
		
	These relationships specify the parameter constraints required to satisfy the unit-mean condition. In practical modeling, an unconstrained fitting is first performed using the measured residual fluctuation samples to obtain reference parameters. Then, under the unit-mean constraint, the remaining free parameter of each candidate distribution is searched around its reference value, while the other parameter is determined by the corresponding constraint relationship. The final constrained parameter is selected such that the resulting unit-mean distribution has the minimum discrepancy from the empirical distribution of the measured fluctuation samples. After the distribution parameters are determined, the stochastic fluctuation term in the dB domain is obtained as:
	
	\begin{equation}
		B_{\mathrm{fluc}}
		=
		10\log_{10}\left(\widetilde{X}_{\mathrm{fluc}}\right).
	\end{equation}
	
	\begin{figure*}[!h]
		\centering
		\includegraphics[width=1.0\textwidth]{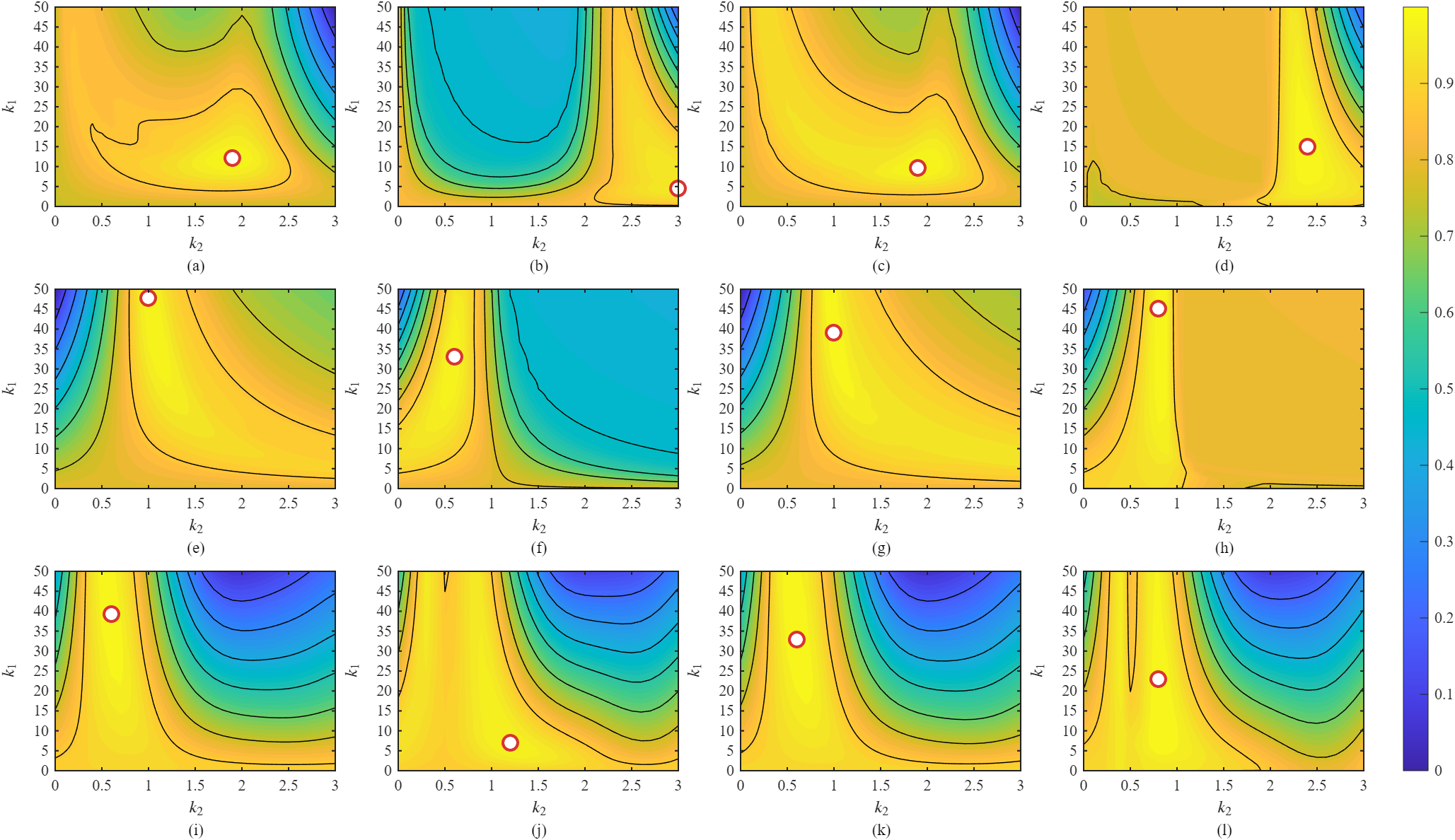}
		\caption{Heatmaps of the combined score \(\bar{S}\) with respect to the parameters \(k_1\) and \(k_2\) for the three candidate correction functions. The white circles denote the optimal parameter pairs. The first, second, and third rows correspond to the sinusoidal, quadratic, and hybrid corrections, respectively. The four columns correspond to the vehicle, UAV, AGV, and human targets, respectively.}
		\label{fig:result_k1k2}
	\end{figure*}
	
	The overall workflow of the proposed measurement-driven modeling method is summarized in Algorithm~\ref{alg:bistatic_rcs_modeling}, where the measured bistatic RCS data and the monostatic RCS model are used to obtain the angular correction term and the statistical fluctuation model.
	
	\section{Model Parameterization and Evaluation}
	
	Based on the modeling method in Section~3, this section parameterizes and evaluates the proposed bistatic RCS model. The angular correction functions are first fitted and compared to determine the deterministic correction term \(G(\beta)\). Then, the residual fluctuation is extracted and statistically modeled in the linear domain. Finally, the complete deterministic--statistical model is evaluated against the measured bistatic RCS data.
	
	\subsection{Fitting and Selection of the Angular Correction}
	
	The three candidate correction functions are employed for fitting. For each candidate function and each parameter pair \((k_1,k_2)\), the deterministic bistatic RCS is computed and compared with the measured result. The fitting quality is evaluated using two complementary metrics, namely the Pearson correlation coefficient \(\rho\) and the root-mean-square error (RMSE) \(\varepsilon\). The correlation coefficient is used to quantify the agreement in angular variation, since it reflects whether the modeled curve follows the measured peak--valley trend. However, correlation alone is insensitive to an overall amplitude offset. In contrast, RMSE directly measures the absolute prediction error in the RCS level, but it may not fully distinguish whether the angular trend is correctly reproduced. Therefore, both metrics are jointly considered: \(\rho\) evaluates the angular-pattern consistency, while \(\varepsilon\) evaluates the amplitude accuracy.
	
	To combine these two metrics, they are first normalized to the range \([0,1]\). The normalized correlation coefficient \(\tilde{\rho}\) and the normalized RMSE score \(\tilde{\varepsilon}\) are defined as:
	\begin{equation}
		\tilde{\rho}
		=
		\frac{\rho-\rho_{\min}}{\rho_{\max}-\rho_{\min}},
		\quad
		\tilde{\varepsilon}
		=
		\frac{\varepsilon_{\max}-\varepsilon}
		{\varepsilon_{\max}-\varepsilon_{\min}},
	\end{equation}
	where \(\rho\) and \(\varepsilon\) denote the raw correlation coefficient and RMSE, respectively, and the subscripts \(\max\) and \(\min\) denote the extreme values over the considered parameter-search space. With this definition, larger values of both \(\tilde{\rho}\) and \(\tilde{\varepsilon}\) indicate better fitting performance.
	
	Since the deterministic bistatic RCS model is expected to reproduce both the absolute RCS level and its angular variation, the combined score should account for both amplitude accuracy and pattern agreement. After normalization, the two metrics are combined using a weighted score. For the \(i\)-th measured incident azimuth, the score is defined as:
	\begin{equation}
		S_i(k_1,k_2)
		=
		\alpha \tilde{\rho}_i(k_1,k_2)
		+
		(1-\alpha)\tilde{\varepsilon}_i(k_1,k_2),
	\end{equation}
	where \(0\leq \alpha \leq 1\) controls the relative importance of angular-pattern consistency and amplitude accuracy.
	
	\begin{figure*}[!h]
		\centering
		\includegraphics[width=1.0\textwidth]{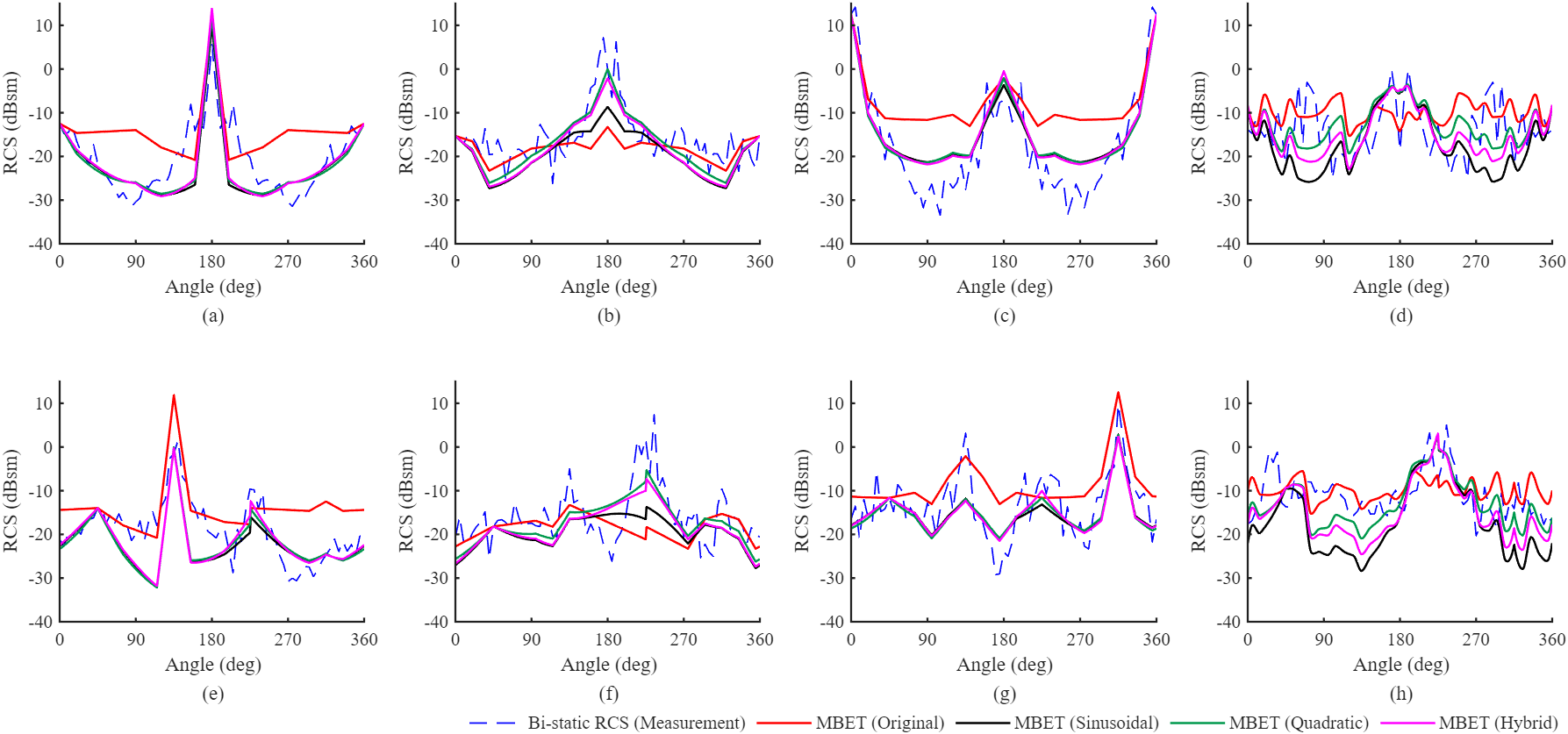}
		\caption{Comparison of the measured bistatic RCS patterns, the original MBET predictions, and the MBET-based predictions with sinusoidal, quadratic, and hybrid angular corrections. The first and second rows correspond to incident azimuths of $0^\circ$ and $45^\circ$, respectively, while the four columns correspond to the vehicle, UAV, AGV, and human targets, respectively.}
		\label{fig:result_paint}
	\end{figure*}
	
	In this work, \(\alpha\) is set to 0.2, so that the normalized RMSE score has a larger weight than the normalized correlation coefficient. This choice is made because the primary objective of the deterministic correction is to reduce the absolute RCS prediction error, which directly affects the target echo power in ISAC channel evaluation. The correlation coefficient is retained as a supplementary trend-consistency term to avoid selecting parameter sets that reduce the amplitude error but produce unreasonable angular patterns. Therefore, the weighted metric emphasizes amplitude accuracy while still preserving the measured angular variation trend. The same weighting setting is used for all targets and all candidate correction functions to ensure a fair comparison.
	
	The overall fitting score for a given target and candidate correction function is obtained by averaging \(S_i\) over all measured incident azimuths:
	\begin{equation}
		\bar{S}(k_1,k_2)
		=
		\frac{1}{N_{\mathrm{inc}}}
		\sum_{i=1}^{N_{\mathrm{inc}}}
		S_i(k_1,k_2),
	\end{equation}
	where \(N_{\mathrm{inc}}\) denotes the number of measured incident azimuths. The optimal parameter pair is selected as:
	\begin{equation}
		(k_1^{\star},k_2^{\star})
		=
		\arg\max_{k_1,k_2}
		\bar{S}(k_1,k_2).
	\end{equation}
	
	The obtained optimal parameters are then used to compare the three candidate correction functions and select the parameterized deterministic angular correction model.
	
	Fig.~\ref{fig:result_k1k2} shows the combined score \(\bar{S}\) over the parameter space \((k_1,k_2)\) for the three candidate correction functions, where \(k_1\in[0,50]\) and \(k_2\in[0,3]\). The white circles denote the optimal parameter pairs selected by the weighted metric. It can be observed that the high-score regions are generally continuous rather than isolated. This indicates that the fitting performance is not determined by a single sensitive parameter point, but by a relatively stable region in the parameter space. Meanwhile, the locations of the optimal parameter pairs vary across sensing targets and correction functions, suggesting that the deviation from the MBET-based baseline prediction is target-dependent. This is expected because different targets have different dominant scattering structures, and their effective scattering responses change differently as \(\beta\) increases.
	
	\begin{table}[!h]
		\caption{Correlation coefficient and RMSE for different angular correction functions.}
		\label{tab:corr_rmse}
		\centering
		\footnotesize
		\renewcommand{\arraystretch}{1.12}
		\setlength{\tabcolsep}{3pt}
		\begin{tabular*}{0.98\linewidth}{@{\extracolsep{\fill}} l l c c c c}
			\toprule
			\textbf{Target} & \textbf{Function} & \textbf{$k_1$} & \textbf{$k_2$} & \textbf{$\rho$} & \textbf{RMSE (dB)} \\
			\midrule
			\multirow{4}{*}{Vehicle}
			& Original   & ---   & ---  & 0.6732 & 12.9701 \\ 
			& Sinusoidal & 12.10 & 1.90 & 0.7995 & 4.9521 \\
			& Quadratic  & 47.70 & 1.00 & 0.7952 & 5.0525 \\
			& Hybrid     & 39.30 & 0.60 & 0.8024 & 5.0652 \\
			\midrule
			\multirow{4}{*}{UAV} 
			& Original   & ---   & ---  & 0.1183 & 8.0505 \\
			& Sinusoidal & 4.60  & 3.00 & 0.6644 & 5.5071 \\
			& Quadratic  & 33.10 & 0.60 & 0.7657 & 4.2476 \\
			& Hybrid     & 7.00  & 1.20 & 0.7502 & 4.6274 \\
			\midrule
			\multirow{4}{*}{AGV} 
			& Original   & ---   & ---  & 0.6114 & 9.9625 \\
			& Sinusoidal & 9.70  & 1.90 & 0.7346 & 5.8228 \\
			& Quadratic  & 39.10 & 1.00 & 0.7336 & 5.8588 \\
			& Hybrid     & 32.90 & 0.60 & 0.7504 & 5.7533 \\
			\midrule
			\multirow{4}{*}{Human} 
			& Original   & ---   & ---  & ---    & 5.4030 \\
			& Sinusoidal & 14.90 & 2.40 & 0.6056 & 4.4407 \\
			& Quadratic  & 45.10 & 0.80 & 0.5871 & 4.5442 \\
			& Hybrid     & 23.00 & 0.80 & 0.5906 & 4.4554 \\
			\bottomrule
		\end{tabular*}
	\end{table}
	
	\begin{table*}[!h]
		\caption{Unconstrained and unit-mean adjusted parameters of the residual fluctuation distributions.}
		\label{tab:fluctuation_fit}
		\centering
		\footnotesize
		\renewcommand{\arraystretch}{1.2}
		\setlength{\tabcolsep}{2.5pt}
		
		\begin{minipage}[t]{0.49\textwidth}
			\centering
			\textbf{Vehicle}
			
			\vspace{1mm}
			\begin{tabular}{@{} l l c c c @{}}
				\toprule
				\textbf{Corr.} & \textbf{Dist.} & \textbf{Raw Params.} & \textbf{Adjusted Params.} & \textbf{JS} \\
				\midrule
				\multirow{3}{*}{Sin.}
				& Lognormal & \((\mu,s)=(0.03,1.16)\) & \((\mu,s)=(-0.38,0.87)\) & 0.07 \\
				& Weibull   & \((\lambda,k)=(1.81,0.87)\) & \((\lambda,k)=(1.05,1.16)\) & 0.06 \\
				& Gamma     & \((\alpha,\theta)=(0.90,2.18)\) & \((\alpha,\theta)=(1.13,0.89)\) & 0.06 \\
				\midrule
				\multirow{3}{*}{Quad.}
				& Lognormal & \((\mu,s)=(0.01,1.18)\) & \((\mu,s)=(-0.39,0.88)\) & 0.08 \\
				& Weibull   & \((\lambda,k)=(1.77,0.90)\) & \((\lambda,k)=(1.04,1.12)\) & 0.06 \\
				& Gamma     & \((\alpha,\theta)=(0.93,2.03)\) & \((\alpha,\theta)=(1.15,0.87)\) & 0.06 \\
				\midrule
				\multirow{3}{*}{Hyb.}
				& Lognormal & \((\mu,s)=(-0.06,1.19)\) & \((\mu,s)=(-0.37,0.86)\) & 0.07 \\
				& Weibull   & \((\lambda,k)=(1.64,0.91)\) & \((\lambda,k)=(1.05,1.14)\) & 0.05 \\
				& Gamma     & \((\alpha,\theta)=(0.94,1.85)\) & \((\alpha,\theta)=(1.14,0.88)\) & 0.05 \\
				\bottomrule
			\end{tabular}
		\end{minipage}
		\hfill
		\begin{minipage}[t]{0.49\textwidth}
			\centering
			\textbf{UAV}
			
			\vspace{1mm}
			\begin{tabular}{@{} l l c c c @{}}
				\toprule
				\textbf{Corr.} & \textbf{Dist.} & \textbf{Raw Params.} & \textbf{Adjusted Params.} & \textbf{JS} \\
				\midrule
				\multirow{3}{*}{Sin.}
				& Lognormal & \((\mu,s)=(0.64,1.11)\) & \((\mu,s)=(-0.30,0.77)\) & 0.17 \\
				& Weibull   & \((\lambda,k)=(3.40,0.78)\) & \((\lambda,k)=(1.06,1.17)\) & 0.18 \\
				& Gamma     & \((\alpha,\theta)=(0.77,5.38)\) & \((\alpha,\theta)=(1.06,0.95)\) & 0.18 \\
				\midrule
				\multirow{3}{*}{Quad.}
				& Lognormal & \((\mu,s)=(0.16,0.98)\) & \((\mu,s)=(-0.34,0.82)\) & 0.06 \\
				& Weibull   & \((\lambda,k)=(1.91,1.00)\) & \((\lambda,k)=(1.07,1.21)\) & 0.07 \\
				& Gamma     & \((\alpha,\theta)=(1.16,1.65)\) & \((\alpha,\theta)=(1.44,0.70)\) & 0.07 \\
				\midrule
				\multirow{3}{*}{Hyb.}
				& Lognormal & \((\mu,s)=(0.38,1.01)\) & \((\mu,s)=(-0.34,0.82)\) & 0.12 \\
				& Weibull   & \((\lambda,k)=(2.43,0.97)\) & \((\lambda,k)=(1.05,1.14)\) & 0.12 \\
				& Gamma     & \((\alpha,\theta)=(1.10,2.24)\) & \((\alpha,\theta)=(1.40,0.71)\) & 0.12 \\
				\bottomrule
			\end{tabular}
		\end{minipage}
		
		\vspace{2mm}
		
		\begin{minipage}[t]{0.49\textwidth}
			\centering
			\textbf{AGV}
			
			\vspace{1mm}
			\begin{tabular}{@{} l l c c c @{}}
				\toprule
				\textbf{Corr.} & \textbf{Dist.} & \textbf{Raw Params.} & \textbf{Adjusted Params.} & \textbf{JS} \\
				\midrule
				\multirow{3}{*}{Sin.}
				& Lognormal & \((\mu,s)=(-0.14,1.32)\) & \((\mu,s)=(-0.55,1.05)\) & 0.04 \\
				& Weibull   & \((\lambda,k)=(1.67,0.78)\) & \((\lambda,k)=(0.97,0.94)\) & 0.05 \\
				& Gamma     & \((\alpha,\theta)=(0.73,2.73)\) & \((\alpha,\theta)=(0.91,1.10)\) & 0.05 \\
				\midrule
				\multirow{3}{*}{Quad.}
				& Lognormal & \((\mu,s)=(-0.13,1.33)\) & \((\mu,s)=(-0.55,1.05)\) & 0.05 \\
				& Weibull   & \((\lambda,k)=(1.68,0.79)\) & \((\lambda,k)=(0.97,0.94)\) & 0.05 \\
				& Gamma     & \((\alpha,\theta)=(0.74,2.66)\) & \((\alpha,\theta)=(0.92,1.08)\) & 0.05 \\
				\midrule
				\multirow{3}{*}{Hyb.}
				& Lognormal & \((\mu,s)=(-0.16,1.30)\) & \((\mu,s)=(-0.51,1.01)\) & 0.04 \\
				& Weibull   & \((\lambda,k)=(1.61,0.81)\) & \((\lambda,k)=(0.99,0.98)\) & 0.05 \\
				& Gamma     & \((\alpha,\theta)=(0.77,2.42)\) & \((\alpha,\theta)=(0.95,1.06)\) & 0.05 \\
				\bottomrule
			\end{tabular}
		\end{minipage}
		\hfill
		\begin{minipage}[t]{0.49\textwidth}
			\centering
			\textbf{Human}
			
			\vspace{1mm}
			\begin{tabular}{@{} l l c c c @{}}
				\toprule
				\textbf{Corr.} & \textbf{Dist.} & \textbf{Raw Params.} & \textbf{Adjusted Params.} & \textbf{JS} \\
				\midrule
				\multirow{3}{*}{Sin.}
				& Lognormal & \((\mu,s)=(1.11,1.53)\) & \((\mu,s)=(-0.46,0.96)\) & 0.26 \\
				& Weibull   & \((\lambda,k)=(6.57,0.67)\) & \((\lambda,k)=(0.87,0.78)\) & 0.27 \\
				& Gamma     & \((\alpha,\theta)=(0.57,16.18)\) & \((\alpha,\theta)=(0.01,75.29)\) & 0.15 \\
				\midrule
				\multirow{3}{*}{Quad.}
				& Lognormal & \((\mu,s)=(0.16,1.14)\) & \((\mu,s)=(-0.42,0.92)\) & 0.08 \\
				& Weibull   & \((\lambda,k)=(2.07,0.89)\) & \((\lambda,k)=(1.02,1.05)\) & 0.09 \\
				& Gamma     & \((\alpha,\theta)=(0.91,2.44)\) & \((\alpha,\theta)=(1.16,0.86)\) & 0.08 \\
				\midrule
				\multirow{3}{*}{Hyb.}
				& Lognormal & \((\mu,s)=(0.63,1.22)\) & \((\mu,s)=(-0.39,0.88)\) & 0.18 \\
				& Weibull   & \((\lambda,k)=(3.47,0.82)\) & \((\lambda,k)=(0.98,0.96)\) & 0.19 \\
				& Gamma     & \((\alpha,\theta)=(0.80,4.91)\) & \((\alpha,\theta)=(0.07,13.75)\) & 0.19 \\
				\bottomrule
			\end{tabular}
		\end{minipage}
	\end{table*}
	
	Using the optimal parameters obtained from Fig.~\ref{fig:result_k1k2}, Fig.~\ref{fig:result_paint} compares the measured bistatic RCS with the MBET-based baseline prediction and the corrected models. The original MBET can capture part of the angular trend because it uses the monostatic RCS observed from the angular bisector direction. However, it still shows noticeable deviations in both amplitude level and angular variation, especially when the bistatic observation geometry differs significantly from the monostatic-equivalent case. After introducing the angular correction term, the modeled curves become closer to the measured RCS for different targets and incident azimuths. This demonstrates that the correction term effectively compensates for the systematic angular deviation that is not described by the original MBET.
		
	The quantitative results in Table~\ref{tab:corr_rmse} further support these observations. The table reports the overall performance over all measured angular samples, whereas Fig.~\ref{fig:result_paint} only shows representative incident-azimuth cases. Compared with the original MBET, all three corrected models generally improve the correlation coefficient and reduce the RMSE, confirming the necessity of introducing an angular correction term. Averaged over the four targets, the sinusoidal, quadratic, and hybrid corrections reduce the RMSE from 9.10 dB for the original MBET prediction to 5.18 dB, 4.93 dB, and 4.98 dB, respectively, corresponding to reductions of approximately 43.0\%, 45.8\%, and 45.3\%. The three correction functions therefore achieve comparable overall improvements, with the quadratic correction providing the lowest average RMSE and the hybrid correction yielding the highest average correlation coefficient. For the human target, the correlation coefficient of the original MBET is not reported because the corresponding prediction is nearly angle-independent, making the correlation coefficient mathematically undefined.
	
	However, the best-performing correction form varies across targets. The hybrid correction gives the highest correlation coefficient for the vehicle and AGV targets, the quadratic correction performs best for the UAV target, and the sinusoidal correction gives the best result for the human target and the lowest RMSE for the vehicle target. This target-dependent behavior indicates that there is no universally optimal correction function for all sensing targets. These results further indicate that the introduction of a geometry-dependent correction is more important than the specific mathematical form adopted. 
	
	The deterministic corrections improve the overall angular trend and RCS level but do not reproduce all local fluctuations. Some fine-scale variations in the measured curves remain, particularly for the UAV and human targets. These residual variations mainly arise because the dominant scattering parts of the target may change with the observation angle. Therefore, the deterministic correction term should be interpreted as a model for the systematic \(\beta\)-dependent variation, while the remaining local mismatch needs to be further described by a statistical fluctuation component.
	
	\subsection{Evaluation and Selection of the Fluctuation Distribution}
	
	To evaluate the residual fluctuation model, the dB-domain residual samples are first converted into the linear-domain fluctuation factors. For each deterministic correction function, the lognormal, Weibull, and gamma distributions are fitted to the measured fluctuation samples. An unconstrained fitting is first performed to obtain reference parameters, and the unit-mean constraint is then imposed to prevent the fluctuation term from changing the average power level of the deterministic model.
	
	\begin{figure*}[!h]
		\centering
		\subfloat[]
		{
			\includegraphics[width=0.23\textwidth]{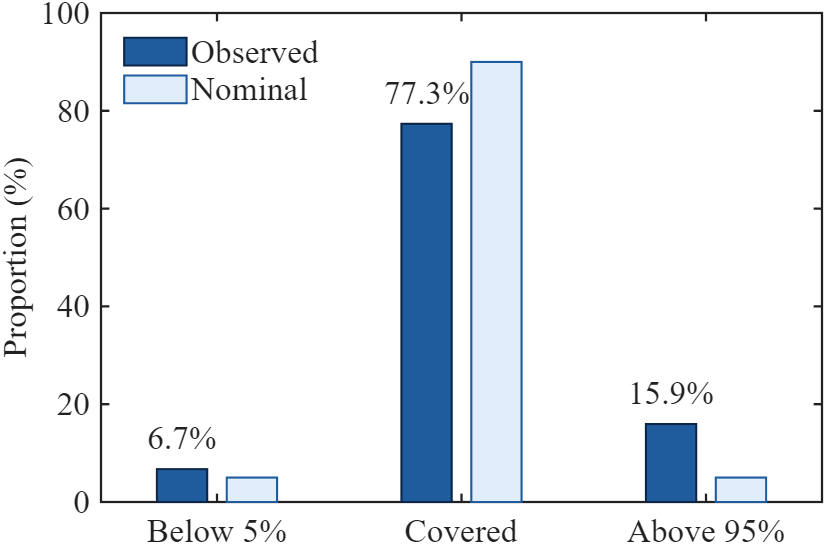}
		}
		\subfloat[]
		{
			\includegraphics[width=0.23\textwidth]{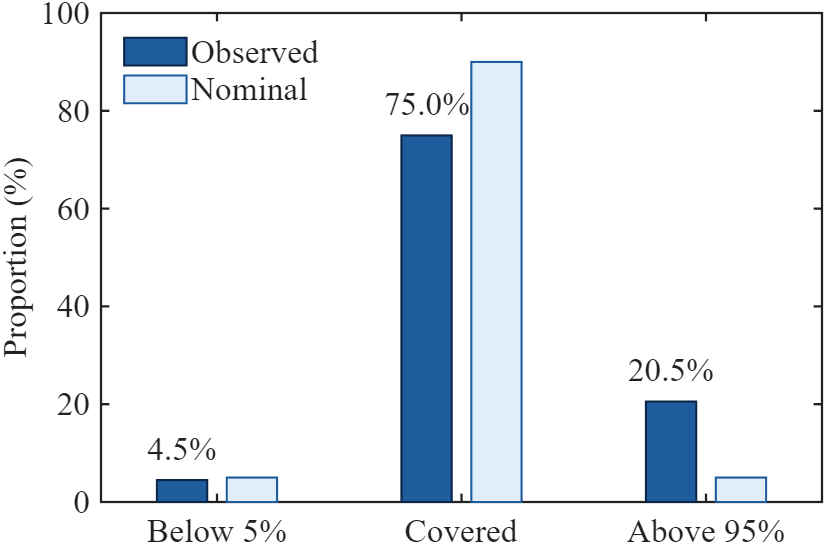}
		}
		\subfloat[]
		{
			\includegraphics[width=0.23\textwidth]{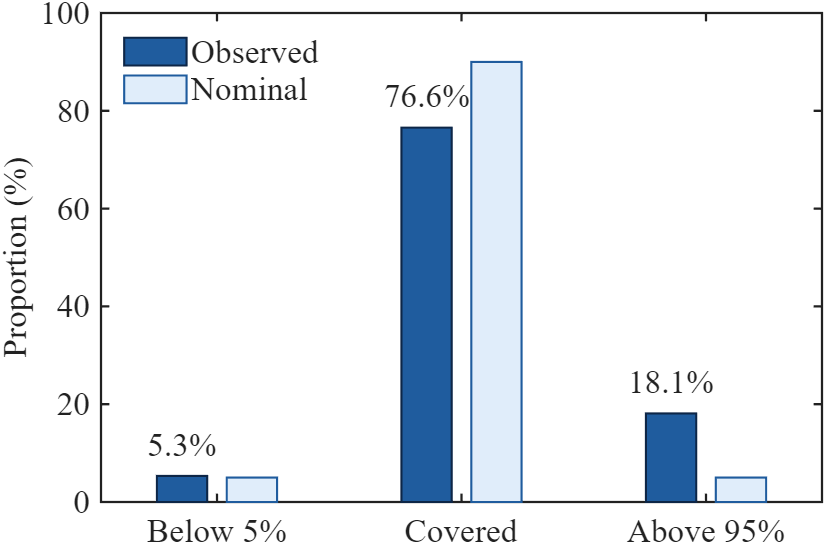}
		}
		\subfloat[]
		{
			\includegraphics[width=0.23\textwidth]{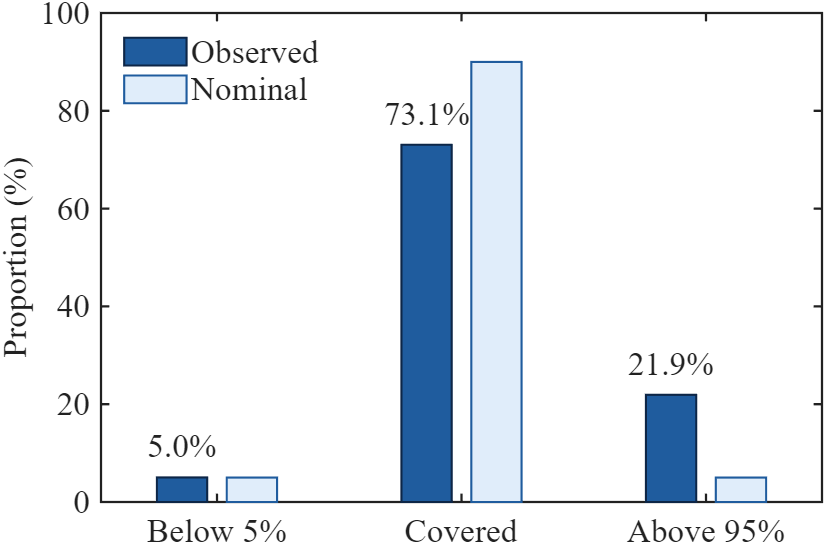}
		}
		\caption{Coverage breakdown of the generated central 90\% prediction interval for four targets. The dark-blue bars denote the observed proportions of measured RCS samples classified as below the 5\% bound, within the 5\%--95\% interval, and above the 95\% bound, while the light-blue bars denote the corresponding nominal proportions of \(5\%\), \(90\%\), and \(5\%\).}
		\label{fig:coverage_breakdown}
	\end{figure*}
	
	After the unit-mean adjustment, the fitted distribution is compared with the empirical fluctuation distribution. In this work, the Jensen--Shannon (JS) divergence is used as the discrepancy measure because it provides a symmetric and bounded measure of the difference between two probability distributions. This property makes it suitable for evaluating the agreement between the empirical histogram of the measured fluctuation samples and the fitted unit-mean distribution. The JS divergence is defined as:
	\begin{equation}
		D_{\mathrm{JS}}(p,q)
		=
		\frac{1}{2}D_{\mathrm{KL}}(p\|m)
		+
		\frac{1}{2}D_{\mathrm{KL}}(q\|m),
	\end{equation}
	where:
	\begin{equation}
		m=\frac{1}{2}(p+q).
	\end{equation}
	Here, \(p\) denotes the empirical probability mass function of the measured fluctuation samples, and \(q\) denotes the probability mass function obtained from the fitted unit-mean distribution over the same bins. A smaller JS divergence indicates a better agreement between the fitted distribution and the measured fluctuation statistics.
	
	The unconstrained fitting parameters, the unit-mean adjusted parameters, and the corresponding minimum JS divergences are summarized in Table~\ref{tab:fluctuation_fit}. For the vehicle and AGV targets, the JS divergence values are relatively close under different correction functions. This suggests that, once the main \(\beta\)-dependent trend has been compensated, the extracted residual fluctuation statistics are not highly sensitive to the specific correction form.
	For the UAV and human targets, the residual samples obtained after the quadratic correction generally yield smaller JS divergence values than those obtained after the other correction functions. This indicates that the quadratic correction leaves residual samples that are more consistent with the fitted positive-valued distributions. A possible reason is that the UAV and human targets exhibit more irregular local scattering variations over the observation angle. Compared with the sinusoidal and hybrid forms, the quadratic correction provides a smoother global compensation of the systematic angular mismatch, and therefore may reduce the remaining structured angular trend in the residual samples. Accordingly, the quadratic correction is adopted as a unified deterministic correction for subsequent fluctuation modeling and RCS generation.
	
	Although no candidate distribution is uniformly optimal after the unit-mean adjustment, the three distributions exhibit comparable JS divergence values in most cases. The lognormal distribution is therefore adopted as a unified model because it provides consistently competitive fitting performance, admits a simple unit-mean parameterization, and avoids target-dependent switching among different distributions.
	
	As a supplementary predictive consistency evaluation, the coverage of the generated central 90\% prediction interval is examined. For each measured incident azimuth \(\phi_i\), \(M=1000\) complete RCS angular patterns are generated over the observation azimuth grid:
	\[
	\phi_n=5^\circ(n-1), \quad n=1,\ldots,73 .
	\]
	For each observation azimuth \(\phi_n\), the 5\% and 95\% quantiles of the \(M\) generated RCS values are defined as:
	\[
	Q_{5,i,n}
	=
	\mathcal{Q}_{0.05}
	\left(
	\left\{
	\hat{\sigma}_{\mathrm{gen}}^{(m)}(\phi_i,\phi_n)
	\right\}_{m=1}^{M}
	\right),
	\]
	\[
	Q_{95,i,n}
	=
	\mathcal{Q}_{0.95}
	\left(
	\left\{
	\hat{\sigma}_{\mathrm{gen}}^{(m)}(\phi_i,\phi_n)
	\right\}_{m=1}^{M}
	\right),
	\]
	where \(\mathcal{Q}_{p}(\cdot)\) denotes the \(p\)-quantile. The measured RCS sample at \((\phi_i,\phi_n)\) is then classified as below, within, or above the interval \([Q_{5,i,n},Q_{95,i,n}]\). Finally, the classification results from all measured incident--observation azimuth pairs are pooled to obtain the coverage breakdown in Fig.~\ref{fig:coverage_breakdown}.
	
	Fig.~\ref{fig:coverage_breakdown} presents the coverage breakdown of the generated central 90\% prediction interval for the four targets. The observed coverage ratios are \(77.3\%\), \(75.0\%\), \(76.6\%\), and \(73.1\%\) for the vehicle, UAV, AGV, and human targets, respectively. Although these values are lower than the nominal 90\% level, the proportions below the lower bound remain close to 5\%, whereas the upper-tail proportions are noticeably larger. This asymmetric behavior indicates that the unified fluctuation model captures the main range of bistatic RCS variations but tends to underestimate occasional high-RCS responses caused by strongly aspect-dependent scattering. Nevertheless, the generated intervals contain the majority of the measured samples, indicating that the proposed model provides a reasonable statistical representation of the dominant bistatic RCS behavior.
	
	\section{Conclusion}
	This paper presented a measurement-driven monostatic-to-bistatic RCS extension model for ISAC channel modeling. A 24-GHz bistatic RCS measurement campaign was conducted for four representative targets, including a vehicle, a UAV, an AGV, and a human body. The measurement results show that the MBET-based baseline provides a useful physically interpretable reference, but clear target-dependent deviations appear as \(\beta\) increases. In addition, local RCS fluctuations remain after deterministic angular correction, indicating that bistatic RCS cannot be fully characterized by a deterministic monostatic-to-bistatic mapping alone.
	
	Based on these observations, the proposed model combines an MBET-based baseline, a \(\beta\)-dependent angular correction term, and a positive residual fluctuation factor in the linear domain. Three two-parameter correction functions were compared using a weighted metric that jointly considers angular-pattern agreement and amplitude error. The results show that the angular correction generally improves the agreement with the measured bistatic RCS compared with the original MBET-based prediction, while the preferred correction form is target-dependent. The residual fluctuation was further modeled using lognormal, Weibull, and gamma distributions under a unit-mean constraint and evaluated by the Jensen--Shannon divergence. The lognormal distribution was adopted as a stable unified fluctuation model. The generated central 90\% prediction interval covers most measured samples, showing that the proposed deterministic--stochastic model captures the dominant statistical behavior of practical bistatic RCS. Overall, the proposed model provides a practical low-complexity approach for extending monostatic RCS models to bistatic RCS generation in ISAC channel evaluation and system-level simulation.
	
	\bibliographystyle{IEEEtran}
	\bibliography{myref}
	
\end{document}